%% file: main.tex
\documentclass{article}

\PassOptionsToPackage{table}{xcolor}
\usepackage[T1]{fontenc}
\usepackage{iclr2027_preprint,times}
\input{math_commands.tex}

\PassOptionsToPackage{table}{xcolor}
\PassOptionsToPackage{numbers,sort&compress}{natbib}
\usepackage[T1]{fontenc}
\usepackage{iclr2027_preprint,times}
\setcitestyle{numbers,square,comma}

\usepackage{amsmath,amssymb}
\usepackage{booktabs,colortbl,multirow,array,tabularx}
\usepackage{pifont}
\usepackage{graphicx}
\usepackage{subcaption}
\usepackage{enumitem}
\usepackage{xspace}
\usepackage{microtype}
\input{samepath_figstyle.tex}
\usepackage[most]{tcolorbox}
\usepackage{xurl}
\definecolor{aRed}{HTML}{C44E52}
\definecolor{aNavy}{HTML}{1F4E79}
\definecolor{rowGrey}{HTML}{F4F6F8}
\usepackage[colorlinks=true,linkcolor=aNavy2,citecolor=aNavy2,urlcolor=aNavy2]{hyperref}
\newcommand{\sys}{\textsc{SamePath}\xspace}
\newcommand{\sysbf}{\textbf{SamePath}\xspace}
\newcommand{\tierfam}{\texttt{Family}\xspace}
\newcommand{\tiercross}{\texttt{Cross}\xspace}
\newcommand{\tierxv}{\texttt{XV}\xspace}
\newcommand{\bal}{\texttt{bal8}\xspace}

\DeclareRobustCommand{\cmark}{\textcolor{aFix}{\ding{52}}}
\DeclareRobustCommand{\xmark}{\textcolor{aLeak}{\ding{55}}}
\DeclareRobustCommand{\pmark}{\textcolor{cMuted}{$\mathbf{\ominus}$}}
\DeclareRobustCommand{\namark}{\textcolor{cMuted}{--}}

\newcommand{\layer}[1]{\ding{\numexpr 201+#1\relax}}

\newcounter{observation}
\newtcolorbox{observation}[1][]{%
  enhanced, breakable=false, sharp corners,
  colback=tNeutral, colframe=cText,
  boxrule=0pt, leftrule=2pt, toprule=0pt, rightrule=0pt, bottomrule=0pt,
  left=6pt, right=6pt, top=3.5pt, bottom=3.5pt,
  before skip=7pt plus 2pt, after skip=7pt plus 2pt,
  fontupper=\normalfont,
  before upper={\refstepcounter{observation}\textbf{Observation~\theobservation.}\ },
  #1}

\title{SamePath:\\Full-Stack Deterministic LLM Inference\\Across GPU Generations and Vendors}

\author{%
  Yifei Wang \quad Jianxing Qin \quad Hancheng Ye \quad Qinsi Wang \quad Tingjun Chen \\
  \textbf{Hai ``Helen'' Li \quad Danyang Zhuo \quad Yiran Chen} \\[3pt]
  {\normalfont Duke University, Durham, North Carolina, USA}%
}

\iclrfinalcopy

\begin{document}

\maketitle
\suppressfloats[t]

\begin{abstract}
\input{sections/0_abstract}
\end{abstract}

\input{sections/1_intro}
\input{sections/2_motivation}
\input{sections/3_overview}
\input{sections/4_design}
\input{sections/6_eval}
\input{sections/7_discussion}
\input{sections/8_related}
\input{sections/9_conclusion}

\bibliographystyle{icml2026}
\bibliography{references}

\end{document}

%% file: math_commands.tex
\usepackage{amsmath,amsfonts,bm}

\def\eqref#1{equation~\ref{#1}}

\def\1{\bm{1}}

\DeclareMathAlphabet{\mathsfit}{\encodingdefault}{\sfdefault}{m}{sl}
\SetMathAlphabet{\mathsfit}{bold}{\encodingdefault}{\sfdefault}{bx}{n}

%% file: samepath_figstyle.tex
\usepackage[scaled=0.92]{helvet}   %
\usepackage{tikz}
\usepackage{pifont}  %
\usetikzlibrary{arrows.meta,positioning,fit,backgrounds,calc,shapes.misc}

\definecolor{fBlue}{HTML}{E3F2FD}     %
\definecolor{fBlueMid}{HTML}{BBDEFB}  %
\definecolor{fBlueDeep}{HTML}{90CAF9} %
\definecolor{fGreen}{HTML}{E8F5E9}    %
\definecolor{fGreenMid}{HTML}{C8E6C9} %
\definecolor{fGreenDeep}{HTML}{A5D6A7}%
\definecolor{fOrange}{HTML}{FFF3E0}   %
\definecolor{fOrangeLine}{HTML}{FFCC80}%
\definecolor{fPink}{HTML}{FFEBEE}     %
\definecolor{fGrey}{HTML}{ECEFF1}     %
\definecolor{fIdle}{HTML}{DADADA}     %
\definecolor{aRed}{HTML}{B1001C}      %
\definecolor{aOrange}{HTML}{BF360C}   %
\definecolor{aNavy}{HTML}{003776}     %
\definecolor{aGrey}{HTML}{666666}     %
\definecolor{aGrid}{HTML}{A5A5A5}     %

\tikzset{
  sp/.style={font=\sffamily\footnotesize, line width=0.8pt,
             line cap=round, line join=round},
  box/.style={draw=black, line width=0.8pt, rounded corners=4.5pt,
              minimum height=11pt, inner xsep=5pt, inner ysep=2.5pt,
              text height=1.6ex, text depth=0.45ex, %
              align=center, font=\sffamily\footnotesize},
  compute/.style={box, fill=fBlue},
  comm/.style={box, fill=fGreen},
  core/.style={box, fill=fOrange},
  host/.style={box, fill=fPink},
  idle/.style={box, fill=fIdle, dash pattern=on 1.5pt off 1.5pt},
  group/.style={draw=black, line width=0.8pt, rounded corners=4.5pt,
                inner sep=5pt},                          %
  dgroup/.style={group, dash pattern=on 3.7pt off 3.7pt}, %
  band/.style={fill=fBlue, rounded corners=6pt, inner sep=4pt}, %
  glabel/.style={font=\sffamily\scriptsize\itshape, inner sep=1.5pt},
  tab/.style={fill=black, text=white, rounded corners=2.5pt,
              font=\sffamily\scriptsize\bfseries, inner xsep=4pt, inner ysep=1.5pt},
  flow/.style={-{Triangle[open, length=4.5pt, width=3.4pt]}, line width=0.8pt}, %
  ctrl/.style={-{Stealth[length=3.5pt, width=2.8pt]}, line width=0.8pt},          %
  dep/.style={-{Stealth[length=3.5pt, width=2.8pt]}, draw=aGrey, line width=0.8pt,
              dash pattern=on 2pt off 1.5pt},                                    %
  move/.style={-{Triangle[length=5pt, width=5pt]}, draw=aGrey, line width=2.4pt}, %
  callout/.style={-{Stealth[length=3.5pt, width=2.8pt]}, draw=aRed, line width=0.8pt},
  note/.style={font=\sffamily\scriptsize\itshape, text=aRed, align=center},
  action/.style={font=\sffamily\scriptsize\bfseries\itshape, text=aNavy},
}
\providecommand{\stepmark}[1]{\ding{\numexpr201+#1\relax}} %

\definecolor{pFamily}{HTML}{90B5D4}\definecolor{pCross}{HTML}{99BCB2}\definecolor{pXv}{HTML}{E1A89A}
\definecolor{pStock}{HTML}{AEB5BC}\definecolor{pStockEdge}{HTML}{8D9297}\definecolor{pSdet}{HTML}{D7BC83}
\definecolor{pVllm}{HTML}{B2A4C6}\definecolor{pOther}{HTML}{A7B797}
\definecolor{tBlue}{HTML}{CADAE8}\definecolor{tPeach}{HTML}{EFCCBC}\definecolor{tNeutral}{HTML}{F4F6F8}
\definecolor{tNeutral2}{HTML}{EDF1F3}\definecolor{tGreen}{HTML}{F0F6F3}\definecolor{tPink}{HTML}{FBF2F2}
\definecolor{tLavender}{HTML}{F0EBF8}
\definecolor{cText}{HTML}{56606B}\definecolor{cTitle}{HTML}{20252B}\definecolor{cMuted}{HTML}{8A949E}
\definecolor{cGrid}{HTML}{D8DDE2}\definecolor{aLeak}{HTML}{C44E52}\definecolor{aFix}{HTML}{2E7D5A}
\definecolor{aNavy2}{HTML}{1F4E79}

%% file: sections/0_abstract.tex
LLM inference is deterministic when the same model checkpoint, prompt and seed always yield bit-identical tokens and log-probabilities across runs. This property underpins stable on-policy reinforcement learning, reproducible evaluation, and verifiable serving. In practice, however, non-determinism arises across every layer of the serving stack: scheduling, speculative decoding and parallelism in the runtime; kernels and compilers; and the instruction sets and tensor cores of the hardware. As a result, existing determinism easily breaks whenever runtime features, model families, GPU generations, or hardware vendors change.

What does it take to make determinism full-stack, agnostic to both runtime and hardware? We present \sys, the first serving system to achieve bit-identical determinism for BF16 checkpoints across NVIDIA and AMD GPUs.
\sys enforces one invariant at every layer of the serving stack, where each output value is computed by the same arithmetic operations in the
same order, regardless of how its request is batched, scheduled, or parallelized.
Its three tiers, \tierfam, \tiercross, and \tierxv, trust progressively fewer hardware operations and so reach
farther: Hopper and Blackwell, four NVIDIA generations, and NVIDIA with AMD.
Across eight GPU types and four models, \sys retains 60--81\% of default non-deterministic throughput within a GPU family and up to 55\% across vendors, outperforming SGLang's same-GPU deterministic mode by up to 2.6$\times$ (\tierfam) and 2.0$\times$ (\tierxv).

Code will be released at \href{https://github.com/Afterglow231/SamePath}{\texttt{github.com/Afterglow231/SamePath}}.

%% file: sections/1_intro.tex
\section{Introduction}
\label{sec:intro}

Mathematically, large language model (LLM) inference is a fixed function: its weights, a prompt, and a sampling seed should determine every output token.
In practice, however, floating-point addition is non-associative, so GPU serving systems can return different outputs for the same request across runs, batch sizes, and GPUs~\citep{atil2024nondeterminism,yuan2025understanding}, a behavior known as \emph{non-determinism}.
In September 2025, Thinking Machines
Lab~\citep{he2025defeating} traced run-to-run variation to GPU kernels whose floating-point reduction order changes with batch size, and eliminated it with batch-invariant kernels.
Within weeks, SGLang and vLLM shipped deterministic modes built on this idea~\citep{sglang2025deterministic,vllm2026batchinvariance}, and reinforcement learning (RL) frameworks such as verl~\citep{verl2026determinism} quickly adopted them for reproducible training.
Subsequent systems have extended this line of work to tensor-parallel invariance~\citep{zhang2026tbik}, lower-overhead enforcement via verify-and-rollback~\citep{gond2026llm42,chu2026margingate} and fixed-shape scheduling~\citep{zhao2026corun,qi2026blocklock}, formally verified execution~\citep{qin2026vosti}, and bitwise-consistent RL rollout and training~\citep{zhu2026unimatch}.

Deterministic inference has been critical to modern LLM applications. In \emph{on-policy RL}, bit-identical log-probabilities between disaggregated rollout servers and policy trainers keep updates strictly on-policy and stabilize training across different parallel layouts and GPU pools~\citep{yao2025offpolicy,liu2025rlcollapse,vllm2025bitwiserl}.
In \emph{model evaluation}, determinism ensures that benchmark scores reflect genuine model differences rather than batching schedules or hardware choice~\citep{biderman2024lessons}.
In \emph{debugging and verifiable serving}, exact replay lets operators reproduce rare production failures~\citep{sglang2025deterministic} and enables third parties to audit untrusted inference providers by re-executing requests~\citep{alves2026eigenai,badash2026hawkeye,cankaya2026bitexact}.

\input{tables/table1}

Despite this rapid progress, existing deterministic serving systems remain fragile whenever runtime features, model families, or GPUs change (Table~\ref{tab:capability}).
The root cause is an architectural mismatch: prior work treats determinism as a localized kernel or scheduling patch rather than a full-stack invariant across all five layers of serving, namely sampling \& algorithm, serving runtime, kernels, compiler lowering, and GPU hardware (\S\ref{sec:motivation-leaks}).
This localized view leaves two gaps.
First, at the \emph{runtime level}, sealing one layer while leaving others unconstrained allows non-determinism to leak through unguarded paths; as small rounding errors cascade across decoding steps, the originating leak is difficult to localize.
As a result, existing systems either leave out serving and model features (such as speculative decoding, prefix caching, or hybrid linear attention models), or silently break when the engine switches to a different execution path at run time.
Second, at the \emph{hardware level}, existing BF16 systems implicitly rely on device-specific arithmetic such as tensor-core accumulation trees, approximate special functions, and warp widths.
These differ across GPU generations and vendors~\citep{fasi2021tensorcores,khattak2026amdmatrix}, which binds bit-exactness to one generation or, at best, to GPUs that share one tensor-core design~\citep{herbert2026fleet}.
Integer-only engines escape this dependence, but only by replacing the BF16 checkpoint with quantized weights~\citep{barry2026detllm,karim2026tritify}.
Crucially, not all of these limitations are of the same kind.
Missing features or model families, such as GDN hybrids or samplers beyond greedy decoding, are coverage gaps that existing systems could extend their own approaches to support.
Cross-generation and cross-vendor parity, by contrast, breaks even when every feature runs, and cannot be restored without explicitly controlling or replacing the underlying arithmetic.

Our \emph{key insight} is that deterministic inference cannot rest on implicit trust in any layer of the stack.
Without a global view from sampling down to silicon, every unexamined assumption can become a silent source of divergence. A compiler may lower identical kernel code to different instructions on a new GPU, a runtime may dispatch an edge case to an unregulated backend, and BF16 matrix or special-function units may round differently across hardware.
Yet \emph{hardware trust need not be all-or-nothing}. GPUs within a family share native BF16 accumulation, whereas GPUs across generations and vendors still share exact integer tensor-core products and IEEE-754 basic arithmetic.
Achieving runtime- and hardware-agnostic determinism therefore requires replacing implicit assumptions with explicit enforcement and validation across the stack: constraining every layer to one invariant, listing the few operations that are trusted, and validating everything else bit for bit.

We present \sysbf, to the best of our knowledge, the first serving system that achieves full-stack determinism for unmodified BF16 checkpoints, with bit-identical tokens and log-probabilities across GPU generations and vendors.
To enforce a single invariant across all five layers without disabling modern serving optimizations, \sys decouples \emph{what arithmetic is computed} (a \emph{numerics plan}) from \emph{how it executes}.
The plan fixes the operations, their order, and their rounding points for each output value, indexed only by logical coordinates such as the absolute token position.
This separation defines a constrained design space in which serving optimizations and device-specific kernels can raise throughput without violating bit-exactness.
Even on a single GPU, \sys is not locked to one static kernel per operator and can switch freely across kernel variants, such as output tile shapes tuned to the batch size, while keeping outputs bit-identical.
Across hardware, \sys offers the invariant in three tiers that trust progressively less of the GPU: \tierfam retains native BF16 tensor cores across NVIDIA Hopper and Blackwell; \tiercross moves linear layers onto exact integer tensor-core arithmetic to span NVIDIA generations from Ampere to Blackwell; and \tierxv restricts scalar math and reductions to standard IEEE-754 and fixed-point operations to bridge NVIDIA and AMD GPUs.
To catch hidden compiler or runtime behaviors that would silently break the invariant, \sys validates every execution path with bit-identical checks at the operator, module, and end-to-end granularities, making determinism verifiable, reproducible, and diagnosable down to individual instructions.

We evaluate \sys across eight GPUs (NVIDIA A100, L40S, H100, H200, B200, and RTX PRO~6000; AMD MI325X and MI300X) on four BF16 models: Qwen3-8B (dense), Qwen3.5-4B and Qwen3.8-27B (hybrid linear attention), and Qwen3.6-35B-A3B (hybrid MoE)~\citep{qwen3_2025,qwen35_4b_card,qwen38_27b_card,qwen36_moe_card}.
With dynamic batching, prefix caching, tensor parallelism, and speculative decoding enabled, \sys produces bit-identical tokens and log-probabilities for every evaluated request across all GPUs within each tier's scope (\tierfam across Hopper and Blackwell, \tiercross across all six NVIDIA GPUs, and \tierxv across all eight GPUs).
On 1,819 MATH-500~\citep{lightman2023verify} and GSM8K~\citep{cobbe2021gsm8k} problems with up to 4,096 generated tokens, default non-deterministic SGLang~\citep{zheng2024sglang} produces zero identical responses between H200 and MI325X, whereas \tierxv reproduces all 1,819 Qwen3.5-4B responses across MI325X, H200, and B200 without measurable accuracy loss.
\sys retains 60--81\% of default non-deterministic throughput under \tierfam and up to 55\% across vendors under \tierxv, outperforming SGLang's same-GPU deterministic mode by up to 2.6$\times$ and 2.0$\times$, respectively, while maintaining 64\% of default throughput on B200, where vLLM's batch-invariant mode drops to 35\%.

In summary, this paper makes the following contributions:
\begin{itemize}[leftmargin=1.4em,itemsep=2pt,topsep=2pt]
  \item A systematic characterization of non-determinism across the five-layer LLM serving stack, showing that determinism relying on implicit trust in any single layer breaks whenever the runtime or hardware changes.
  \item An execution-decoupled serving design that separates the numerics plan from execution and validates it with multi-level check gates, allowing modern serving optimizations and deployment configurations to vary freely while preserving bit-identical outputs.
  \item \sys, a deterministic serving system that delivers cross-generation and cross-vendor portability across diverse GPU and model architectures, while maintaining practical token throughput.
\end{itemize}

%% file: tables/table1.tex
\begin{table}[t]
\centering
\caption{\textbf{Determinism scope across LLM inference systems.} \sys is the only system achieving runtime- and hardware-agnostic bit-exactness on unmodified BF16 checkpoints across NVIDIA and AMD GPUs. Runtime and model gaps are mostly coverage limits, whereas cross-hardware gaps stem from relying on device-specific arithmetic (\S\ref{sec:motivation-prior}). Baseline details and verification boundaries appear in \S\ref{sec:eval} and \S\ref{sec:discussion}.}
\label{tab:capability}
\vspace{4pt}

{\footnotesize
  \cmark~supported \qquad
  \pmark~with a limit \qquad
  \xmark~unsupported \qquad
  \namark~not applicable
}\\[4pt]

\newcommand{\Trot}[1]{\multicolumn{1}{c}{\rotatebox{60}{\scriptsize #1}}}%
\footnotesize
\setlength{\tabcolsep}{2.8pt}%
\renewcommand{\arraystretch}{1.14}%
\resizebox{\linewidth}{!}{%
\begin{tabular}{l cccccc cccc ccccc}
\toprule
& \multicolumn{6}{c}{\footnotesize\textbf{Runtime-Agnostic}}
& \multicolumn{4}{c}{\footnotesize\textbf{Model \& Format}}
& \multicolumn{5}{c}{\footnotesize\textbf{Hardware-Agnostic}} \\
\cmidrule(lr){2-7}\cmidrule(lr){8-11}\cmidrule(l){12-16}
\textbf{System}
& \Trot{Batch inv.} & \Trot{Chunk prefill} & \Trot{Prefix cache} & \Trot{TP inv.}
& \Trot{Spec.\ decode} & \Trot{Top-$k$/top-$p$}
& \Trot{Unmod.\ BF16} & \Trot{Dense} & \Trot{GDN hybrid} & \Trot{Sparse MoE}
& \Trot{Same GPU} & \Trot{Same arch.} & \Trot{H200$\leftrightarrow$B200} & \Trot{NVIDIA gens} & \Trot{NV$\leftrightarrow$AMD} \\
\midrule
Non-Det.\ Engines~\cite{zheng2024sglang,kwon2023vllm}
  & \xmark & \xmark & \xmark & \xmark & \xmark & \xmark
  & \namark & \namark & \namark & \namark
  & \xmark & \xmark & \xmark & \xmark & \xmark \\
SGLang det.~\cite{sglang2025deterministic}
  & \cmark & \pmark & \pmark & \pmark & \xmark & \cmark
  & \cmark & \cmark & \pmark & \cmark
  & \cmark & \cmark & \xmark & \xmark & \xmark \\
vLLM batch-inv.~\cite{vllm2026batchinvariance}
  & \cmark & \pmark & \pmark & \pmark & \xmark & \cmark
  & \cmark & \cmark & \xmark & \cmark
  & \cmark & \cmark & \xmark & \xmark & \xmark \\
TBIK~\cite{zhang2026tbik}
  & \pmark & \xmark & \xmark & \cmark & \xmark & \cmark
  & \cmark & \cmark & \xmark & \xmark
  & \pmark & \xmark & \xmark & \xmark & \xmark \\
Vosti~\cite{qin2026vosti}
  & \cmark & \cmark & \cmark & \xmark & \xmark & \pmark
  & \cmark & \cmark & \xmark & \xmark
  & \cmark & \xmark & \xmark & \xmark & \xmark \\
LLM-42~\cite{gond2026llm42}
  & \cmark & \cmark & \pmark & \xmark & \pmark & \pmark
  & \cmark & \cmark & \xmark & \pmark
  & \cmark & \xmark & \xmark & \xmark & \xmark \\
UniMatch~\cite{zhu2026unimatch}
  & \cmark & \cmark & \cmark & \cmark & \pmark & \pmark
  & \cmark & \cmark & \cmark & \cmark
  & \cmark & \xmark & \xmark & \xmark & \xmark \\
Fleet~\cite{herbert2026fleet}
  & \cmark & \pmark & \pmark & \cmark & \pmark & \pmark
  & \cmark & \cmark & \pmark & \pmark
  & \cmark & \cmark & \pmark & \xmark & \xmark \\
DetLLM~\cite{barry2026detllm,karim2026tritify}
  & \pmark & \xmark & \xmark & \xmark & \xmark & \xmark
  & \xmark & \cmark & \xmark & \cmark
  & \cmark & \cmark & \cmark & \cmark & \pmark \\
\midrule
\rowcolor{tBlue!35}
\textbf{SamePath \tierfam}
  & \cmark & \cmark & \cmark & \cmark & \cmark & \cmark
  & \cmark & \cmark & \cmark & \cmark
  & \cmark & \cmark & \cmark & \xmark & \xmark \\
\rowcolor{tBlue!35}
\textbf{SamePath \tiercross}
  & \cmark & \cmark & \cmark & \cmark & \cmark & \cmark
  & \cmark & \cmark & \cmark & \cmark
  & \cmark & \cmark & \cmark & \cmark & \xmark \\
\rowcolor{tBlue!52}
\textbf{SamePath \tierxv}
  & \cmark & \cmark & \cmark & \cmark & \cmark & \cmark
  & \cmark & \cmark & \cmark & \cmark
  & \cmark & \cmark & \cmark & \cmark & \cmark \\
\bottomrule
\end{tabular}}
\end{table}

%% file: sections/2_motivation.tex
\section{Background and Motivation}
\label{sec:motivation}
\label{sec:motivation-defs}

We define two LLM serving runs as \emph{bit-identical} when, for the same checkpoint, prompt, sampling parameters, and seed, they return the same token IDs and the same bits of every log-probability.
We call this property \emph{bit-exactness}.
Requiring exact log-probability bits matters in practice. On-policy RL importance ratios and verification audits directly consume log-probabilities~\citep{yao2025offpolicy}, and identical token sequences can still mask divergent log-probabilities (\S\ref{sec:motivation-prior}).

Throughout the paper, we evaluate bit-exactness along two axes.
A system is \emph{runtime-agnostic} if its outputs stay bit-identical under dynamic batching, chunked prefill, prefix caching, any supported tensor-parallel (TP) degree, and speculative decoding.
It is \emph{hardware-agnostic} if its outputs stay bit-identical across the GPU models, generations, and vendors of a stated deployment.

\subsection{Existing Determinism Is Fragile}
\label{sec:motivation-prior}

\paragraph{Across runtime features.}
On a single GPU, the production deterministic modes hold under dynamic batching. On an H100, SGLang's deterministic mode returns bit-identical responses at concurrency 64 and 8 for all four models that we test (16/16 each).
The guarantee ends at the features that each system covers.
Under the same mode, our measurement shows that turning on speculative decoding changes all 256 responses (Table~\ref{tab:leaks}).
vLLM's batch-invariant mode refuses to start on Gated DeltaNet (GDN) hybrid models.
TBIK~\citep{zhang2026tbik}, which targets invariance to the TP degree, returns 0/64 bit-identical Qwen3-8B responses between concurrency 64 and 8 under its released configuration, as the engine beneath it switches attention kernels at small decode batches.

\input{tables/table2}

\paragraph{Across GPU generations.}
SGLang's deterministic mode and vLLM's batch-invariant mode both return 64/64 bit-identical Qwen3-8B responses between an H100 and an H200 (both Hopper).
Between Hopper and Blackwell (B200), both return 0/64, and the first log-probability already differs at the first generated token.
At the same time, vLLM's batch-invariant mode drops from 85\% of default throughput on H100 to 35\% on B200.

\paragraph{Across vendors.}
We ran default non-deterministic SGLang on an NVIDIA H200 and an AMD MI325X using identical BF16 checkpoints, prompts, and sampling parameters across all 1,819 problems of MATH-500~\citep{lightman2023verify} and GSM8K~\citep{cobbe2021gsm8k}. Default SGLang does not apply per-request seeds, so this comparison measures the end-to-end difference between two default deployments, including their sampling randomness. \footnote{One sample per problem, up to 4,096 generated tokens. Qwen3-8B runs in thinking mode; Qwen3.5-4B in non-thinking mode. On MATH-500, 45.0\% (H200) and 51.2\% (MI325X) of the Qwen3-8B answers reach the 4,096-token limit.}
Not a single response is bit-identical for either model, and token trajectories split almost immediately.
Half of all Qwen3-8B responses diverge by token~9, and 1,315 of 1,819 within the first 32 tokens.
For Qwen3.5-4B, 1,811 of 1,819 responses diverge in tokens at a median of token~18, and the remaining 8 differ only in log-probabilities. Sampling randomness does not explain all of it. In 1,610 Qwen3-8B and 1,576 Qwen3.5-4B responses, a returned log-probability already differs before the first differing token, while both GPUs are still processing identical tokens. With per-request seeds applied, SGLang's deterministic mode also returns 0/16 bit-identical responses between an H100 and an MI300X for each of the two models.
As generation is autoregressive, these early divergences compound and alter downstream benchmark accuracy, flipping 37--103 pass/fail verdicts per model and benchmark.
On MATH-500, Qwen3-8B scores 55.0\% on H200 versus 48.6\% on MI325X (50 problems solved exclusively on H200 vs.\ 18 on MI325X), whereas for Qwen3.5-4B the gap has the opposite sign: 84.8\% on H200 versus 87.8\% on MI325X.
\citet{fuadi2026crova} also report the same cross-vendor mismatch at the logit level and show that upcasting to FP32 reduces it but still leaves bitwise equality almost unchanged.

\paragraph{Coverage gaps versus structural limits.}
The failures above and in Table~\ref{tab:capability} fall into two distinct categories.
Missing features or model families are coverage gaps, such as vLLM's batch-invariant mode failing to start on GDN hybrids or Vosti~\citep{qin2026vosti} currently implementing only greedy decoding.
We view neither as an inherent barrier, as each system could extend its existing approach to cover those cases.
By contrast, cross-generation and cross-vendor divergence is structural.
Both production modes already run on H100 and B200 yet return 0/64 bit-identical responses across the two GPUs, because their arithmetic follows kernels and hardware units that change with the silicon.
Adding feature coverage cannot close this gap, which instead requires fixing the accumulation order within a GPU family and replacing native arithmetic beyond it (\S\ref{sec:motivation-trust}).

\begin{observation}
Existing determinism holds in the setting where it was tested, while enabling another runtime feature or moving to another GPU generation breaks it. Across vendors, default serving changes a model's benchmark scores.
\end{observation}

\subsection{Five Layers of Non-Determinism Leaks}
\label{sec:motivation-leaks}

Bit-identical outputs across configurations and GPUs can be guaranteed only when every output value is produced by the same sequence of rounded arithmetic operations, and five layers of the serving stack each decide part of that sequence.
While bringing BF16 serving to eight GPUs from two vendors, we met leaks at every layer. Table~\ref{tab:leaks} lists examples.

\begin{list}{}{\setlength{\leftmargin}{1.3em}\setlength{\labelwidth}{0.95em}\setlength{\labelsep}{0.35em}%
\setlength{\itemsep=2.5pt}\setlength{\parsep=0pt}\setlength{\topsep=3pt}}

\item[\layer{1}] \textbf{Sampling \& Algorithm.}
This layer turns continuous logits and routing scores into discrete per-token decisions (token sampling, speculative draft verification, and MoE expert routing) and computes the returned log-probabilities.
Non-determinism enters whenever two code paths make the same choice, or compute the same probability, using different random streams, summation orders, or tie-breaking rules.
For example, enabling speculative decoding routes verification through a different sampling and log-probability path than standard decode (Table~\ref{tab:leaks}), while floating-point top-$p$ prefix sums and unstable MoE router tie-breaking can flip discrete selections across backends or hardware.

\item[\layer{2}] \textbf{Runtime.}
This layer orchestrates execution across requests and devices, managing continuous batching, chunked prefill, prefix caching, tensor-parallel collectives, and backend dispatch.
Non-determinism enters whenever runtime scheduling, sharding, or dispatch heuristics alter how an operation is partitioned, ordered, or mapped to kernels.
For example, at $\text{TP}=4$, collective all-reduce topologies sum partial results in a rank-dependent order that diverges from single-GPU execution (Table~\ref{tab:leaks}), whereas $\text{TP}=2$ masks this leak because floating-point addition is commutative ($a+b=b+a$); likewise, chunk boundaries, prefix-cache hits~\citep{qin2026vosti}, or automatic backend selection can silently steer identical requests down different execution paths.

\item[\layer{3}] \textbf{Kernels.}
This layer implements the core linear, attention, and normalization operators through vendor math libraries (cuBLAS and rocBLAS), kernel libraries (FlashAttention~\citep{dao2022flashattention} and FlashInfer~\citep{ye2025flashinfer}), and custom GPU kernels.
Non-determinism enters whenever a kernel chooses its tile shape or reduction split from the batch shape or from the GPU, changing the order in which partial sums accumulate.
For example, under default SGLang with greedy decoding on an H100, changing the concurrency from 64 to 8 changes every response, and a single cuBLAS BF16 matrix product returns different bits on an H100 and a B200 in 4 of 28 shape and batch-size combinations.

\item[\layer{4}] \textbf{Compiler.}
This layer translates high-level kernel source and DSLs (such as Triton~\citep{tillet2019triton}, CuTe DSL, CUDA, and HIP) into the instructions of each GPU.
Non-determinism enters whenever architecture-specific lowering passes generate different instruction sequences for the same kernel code across GPUs. Whether a multiply and an add are fused, whether scalar operations are packed, and whether a loop maps to a tensor-core instruction all shift where results are rounded.
For example, on Blackwell (B200), Triton silently lowers BF16-loaded FP32 dot products of 64 or more rows to TF32 tensor cores instead of Hopper's sequential FP32 FMA chains, and FlashInfer's JIT-compiled normalization emits packed, unfused multiply and add instructions rather than Hopper's fused multiply-add chain (Table~\ref{tab:leaks}).

\item[\layer{5}] \textbf{Hardware.}
This layer executes the lowered instructions on physical silicon: matrix units, special-function units (\texttt{exp}, \texttt{log}, \texttt{rsqrt}), and SIMT execution lanes.
Non-determinism enters whenever two GPUs return different bits for the same operation: floating-point matrix units accumulate and round products in undocumented ways that differ across generations and vendors~\citep{fasi2021tensorcores,khattak2026amdmatrix}, approximate special functions are specified only by an error bound, and block reductions run over 32-lane warps on NVIDIA but 64-lane wavefronts on AMD.
For example, in our operator scan between an H100 and an MI325X, every integer matrix product matches, while 30 other operators differ, all using special functions or warp-width reductions (Table~\ref{tab:leaks}).

\end{list}

\subsection{From Implicit Trust to Explicit Trust}
\label{sec:motivation-trust}

Non-determinism can arise at any layer of the serving stack, and a leak in any single layer breaks end-to-end bit-exactness.
Making a single layer deterministic is therefore not enough, as the other layers still decide what that layer computes.
For example, a batch-invariant kernel does not help when the runtime dispatches to a different kernel, or when the compiler lowers it to different instructions on a new GPU.
A system that seals one layer is thus \emph{implicitly trusting} every other layer to return the same bits.
Moreover, not every leak can be patched where it occurs.
While the four software layers can be constrained and verified in code, silicon behavior cannot be rewritten, leaving a system only the choice of which hardware operations to rely on.
Achieving bit-exactness across runtimes and GPUs therefore requires \emph{making this trust explicit} by constraining the behavior of every software layer and naming the hardware operations that the system relies on.

Crucially, \textbf{the set of reliable hardware operations depends on how far a deployment reaches}, revealing three natural boundaries.
\emph{Native BF16 matrix units} agree within one GPU family: under a fixed accumulation order, BF16 tensor-core arithmetic matches bit for bit across the two Hopper and two Blackwell GPUs we evaluate (\S\ref{sec:eval-identity}), whereas Ada tensor cores and AMD matrix cores accumulate differently~\citep{herbert2026fleet,khattak2026amdmatrix}.
\emph{Approximate special functions} agree across generations within one vendor: NVIDIA's exponential and reciprocal-square-root instructions return identical bits on an H100 and an RTX PRO~6000 across all $2^{32}$ FP32 inputs, and a single software model reproduces them bit for bit on Ampere, Ada, and Blackwell~\citep{xie2026sfusim}, whereas operators relying on them diverge on the AMD MI325X.
\emph{Exact integer matrix products and IEEE-754 basic arithmetic} agree across all eight GPUs we evaluate (\S\ref{sec:eval-identity}): every integer matrix product matches between an H100 and an MI325X, and a matrix product built from exact \texttt{int8} products is bit-identical between an H100 and a B200 across all 28 cases, including the 4 where cuBLAS BF16 diverges.

Hardware trust is therefore not all-or-nothing: trusting fewer hardware operations widens a deployment's hardware reach, but requires replacing faster native units with portable arithmetic (\S\ref{sec:eval-cost}).
Within one GPU family, a system can keep native BF16 matrix units and stay closest to default throughput.
Across generations of one vendor, it must rebuild matrix products from exact integer arithmetic, while still relying on that vendor's special functions and reduction operations.
Across vendors, only exact integer matrix products and IEEE-754 basic arithmetic remain shared, requiring portable software special functions and fixed-point reductions.

\begin{observation}
Bit-exactness across runtimes and heterogeneous GPUs requires constraining every software layer and making hardware trust explicit, tiered by how far a deployment reaches.
\end{observation}

%% file: tables/table2.tex
\begin{table}[t]
\caption{\textbf{Non-determinism leaks observed across all five layers of the LLM serving stack} during multi-GPU and cross-vendor deployment. Sequence counts report bit-identical responses ($T=1.0$, 512 generated tokens) unless noted.}
\label{tab:leaks}
\centering
\footnotesize
\setlength{\tabcolsep}{4pt}
\renewcommand{\arraystretch}{1.18}
\begin{tabularx}{\linewidth}{@{} l >{\raggedright\arraybackslash}X >{\raggedright\arraybackslash}X r @{}}
\toprule
\textbf{Layer} & \textbf{Observed leak} & \textbf{Runs compared} & \textbf{Result} \\
\midrule
\rowcolor{tNeutral}
\layer{1}\ \textbf{Sampling \&} & Verify/decode sampler mismatch & SGLang, speculation on vs.\ off & 0/256 \\
\rowcolor{tNeutral}
\hphantom{\layer{1}}\ \textbf{Algorithm} & Separate log-prob computation & Qwen3.5-4B, verify vs.\ decode & 0/64 \\
\layer{2}\ \textbf{Runtime} & All-reduce summation order & TP\,=\,4 on four H200s vs.\ one GPU & 0/224 \\
\rowcolor{tNeutral}
\layer{3}\ \textbf{Kernels} & Reduction split by batch shape & Default SGLang, concurrency 64 vs.\ 8 & 0/16 \\
\rowcolor{tNeutral}
 & Matrix-product tiling by GPU & cuBLAS BF16, H100 vs.\ B200 & 24/28 shapes \\
\layer{4}\ \textbf{Compiler} & FP32 dot product lowered to TF32 & Triton, B200 vs.\ Hopper & 0/64 \\
 & Packed multiply-add vs.\ FMA chain & FlashInfer JIT, B200 vs.\ H100 & 0/192 \\
\rowcolor{tNeutral}
\layer{5}\ \textbf{Hardware} & Special functions and lane width & Per-operator scan, H100 vs.\ MI325X & 30 differ \\
\bottomrule
\end{tabularx}
\end{table}

%% file: sections/3_overview.tex
\section{System Overview}
\label{sec:overview}

\input{figures/fig1_float}

\sys enforces a single invariant across all five layers of LLM serving (Figure~\ref{fig:overview}).
Within a deployment tier, the generated token IDs and FP32 log-probabilities depend solely on the unmodified BF16 checkpoint, input prompt, sampling parameters, and random seed.
Serving conditions (batch composition, chunked prefill, prefix-cache hits, TP degree, and speculative decoding) and the underlying GPU model affect serving speed only.
Following the principles of \S\ref{sec:motivation-trust}, \sys combines a \emph{numerics plan} that constrains all four software layers, three \emph{tiers} that declare the trusted hardware operations, and \emph{check gates} that admit an execution variant only after it reproduces the plan bit for bit.
For users, \sys preserves SGLang's standard request API and requires only a launch-time flag to select a tier.

\paragraph{Separating the Numerics Plan from Execution.}
\sys separates a tier's \emph{numerics plan} from its \emph{execution}; the dashed line in Figure~\ref{fig:overview} marks the boundary.
The numerics plan fixes the arithmetic that determines each output value (the operations performed, their reduction order, and their rounding points) by indexing those rules with logical coordinates of the request and model instead of dynamic serving state or device properties.
Everything outside that plan belongs to execution, including runtime scheduling, output tile shapes, weight layouts, and device-specific kernel variants.
Making this boundary explicit separates the choices at each layer that affect bit-exactness from those that affect performance.
\sys thereby defines a constrained design space, in which scheduling, tiling, and kernels can be tuned to each batch shape and GPU for throughput without altering output bits.
Even on a single GPU, an operator is not bound to one implementation, as \sys can vary output tile shapes across batch sizes, swap weight layouts when memory is tight, or replace Triton kernels with hand-written implementations while keeping every output bit identical (\S\ref{sec:hw-execution}).

\paragraph{Three Tiers of Hardware Trust.}
To match the three hardware boundaries from \S\ref{sec:motivation-trust}, \sys provides three tiers (bottom row of Figure~\ref{fig:overview}).
\begin{itemize}[leftmargin=1.4em,itemsep=2pt,topsep=2pt]
  \item \textbf{\tierfam} targets one GPU family, NVIDIA Hopper and Blackwell, and keeps native BF16 matrix units.
  \item \textbf{\tiercross} spans NVIDIA generations from Ampere to Blackwell. It rebuilds linear layers from exact \texttt{int8} matrix products and the remaining dot products as ordered FP32 FMA chains, while still trusting NVIDIA's special functions and warp-width reductions.
  \item \textbf{\tierxv} bridges NVIDIA and AMD GPUs. It trusts exact integer matrix products and IEEE-754 basic arithmetic, and computes special functions and reductions in software.
\end{itemize}
Within each tier, every supported GPU produces identical bits, whereas different tiers follow distinct arithmetic sequences and therefore produce different bit streams.

\paragraph{Check Gates and the Audit Loop.}
As unexamined runtime or compiler changes can silently violate the numerics plan, every execution variant must be checked before it serves requests.
A \emph{check gate} admits an execution variant only after it matches the plan bit for bit at three levels: each kernel variant against the tier's reference kernel on fixed inputs, each model module against a recorded trace, and full responses against the tier's \emph{reference archive} of token IDs and log-probabilities.
The archive is recorded once per tier, on an H100 for \tierfam and \tiercross and on an MI325X for \tierxv, and a new GPU, driver, or compiler must reproduce it.
When the end-to-end check diverges, an \emph{audit loop} works backward through these checks, using operator hashes to isolate differing standalone kernels, per-module traces to find the first diverging layer, and compiled-instruction diffs (PTX on NVIDIA, AMDGCN on AMD) to pinpoint the cause.

%% file: figures/fig1_float.tex
\begin{figure}[t]
\centering
\input{figures/fig1_overview}
\caption{\textbf{\sys overview.} The five rows mirror the layers characterized in \S\ref{sec:motivation-leaks} (typical leaks in red). Within the \emph{numerics plan}, bars span the tiers that apply each rule; Layer~\layer{5} lists the exact hardware operations each tier trusts, shrinking from left to right as hardware reach widens. Below the dashed boundary, \emph{execution} varies freely with batch shape and GPU inside this constrained space, guarded by multi-level check gates against a reference archive.}
\label{fig:overview}
\end{figure}
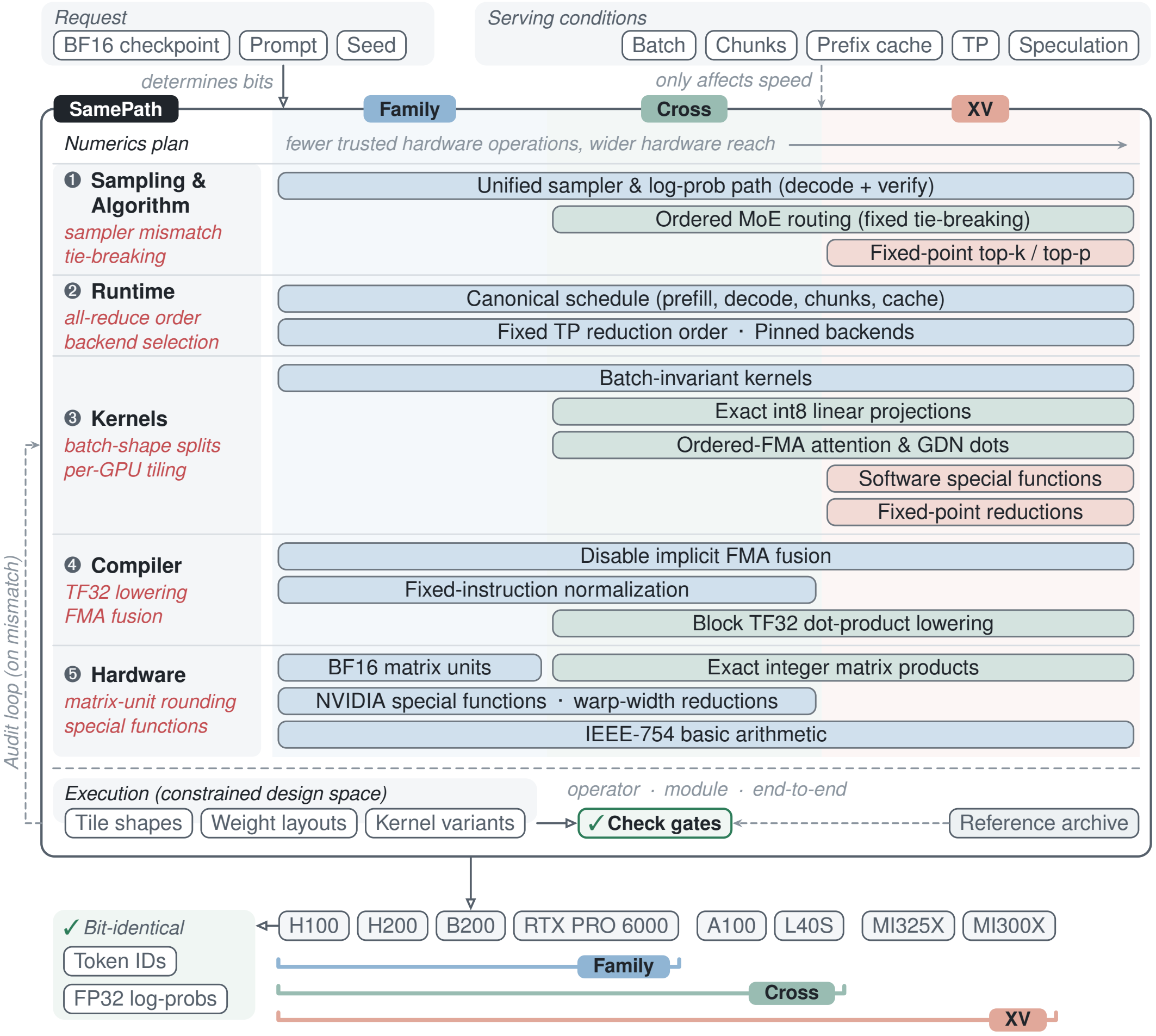

%% file: figures/fig1_overview.tex
\def\ovF{\fontsize{7.9}{9.2}\selectfont}%
\def\ovS{\fontsize{7.3}{8.3}\selectfont}%
\begin{tikzpicture}[x=1pt, y=1pt, line cap=round, line join=round,
  every node/.style={text=cText, font=\sffamily\ovF},
  pill/.style={draw=cText, line width=0.55pt, fill=white, rounded corners=2.8pt,
    minimum height=10pt, inner xsep=3.4pt, inner ysep=0pt, text height=5.5pt, text depth=0.8pt},
  panel/.style={fill=tNeutral, rounded corners=4pt},
  plab/.style={font=\sffamily\ovS\itshape, inner sep=0pt, anchor=north west},
  barlab/.style={inner sep=0pt, text height=5.5pt, text depth=0.8pt, text=cTitle},
  chip/.style={rounded corners=2.5pt, font=\sffamily\ovS\bfseries, text=cTitle,
    minimum height=9.5pt, inner xsep=5.5pt, inner ysep=0pt, text height=5.4pt, text depth=0.6pt},
  hint/.style={font=\sffamily\ovS\itshape, text=cMuted, inner sep=0pt},
  flowa/.style={-{Triangle[open, length=4.2pt, width=3.5pt]}, draw=cText, line width=0.7pt},
  depa/.style={-{Stealth[length=3.4pt, width=2.8pt]}, draw=cMuted, line width=0.6pt,
    dash pattern=on 2pt off 1.5pt},
  trusta/.style={-{Stealth[length=3.6pt, width=3pt]}, draw=cMuted, line width=0.6pt},
]
\def\xS{13}\def\xE{397}                    %
\def\xLa{17}\def\xLb{89}                   %
\def\xFa{93}\def\xFb{188}\def\xCa{188}\def\xCb{283}\def\xXa{283}\def\xXb{393}
\def\yB{-33}                               %
\def\yH{-45.5}                             %
\def\pp{11.6}\def\bh{4.6}                  %
\def\rA{-52}
\def\rB{-90.5}
\def\rC{-118.5}
\def\rD{-180.2}
\def\rE{-218.7}
\def\rF{-257.2}
\def\ySep{-261.2}                          %
\def\yXt{-264.7}                           %
\def\yX{-280.2}                            %
\def\yXb{-287.7}                           %
\def\yZ{-291.7}                            %
\def\yG{-315.7}                            %
\def\ovBar#1#2#3#4#5{%
  \pgfmathsetmacro\yc{#3}%
  \draw[fill=#4!42, draw=cText!85, line width=0.55pt, rounded corners=2.8pt]
    (#1+2,\yc-\bh) rectangle (#2-2,\yc+\bh);
  \node[barlab] at ({(#1+#2)/2},\yc) {#5};}
\def\sep{\enspace\textperiodcentered\enspace}
\def\ovLeak#1{{\ovS\itshape\color{aLeak}#1}}
\def\ovRow#1#2#3#4#5#6{%
  \node[anchor=west, align=left, inner sep=0pt, font=\sffamily\ovF] at (\xLa+3.5,{(#1+#2)/2})
    {\makebox[9.5pt][l]{\color{cText}\stepmark{#3}}{\color{cTitle}\bfseries #4}\\[-0.2pt]
     \ovLeak{#5}\\[-0.8pt]\ovLeak{#6}};}
\def\lc#1#2#3#4{(#1+#2)/2+((#3-1)/2-#4)*\pp}
\fill[panel] (\xS,4) rectangle (149,-18);
\node[plab] at (\xS+4,1.4) {Request};
\node[pill, anchor=west] (ck) at (\xS+4,-11) {BF16 checkpoint};
\node[pill, right=3pt of ck] (pr) {Prompt};
\node[pill, right=3pt of pr] (sd) {Seed};

\fill[panel] (163,4) rectangle (\xE,-18);
\node[plab] at (167,1.4) {Serving conditions};
\node[pill, anchor=east] (sp) at (\xE-4,-11) {Speculation};
\node[pill, left=3pt of sp] (tp) {TP};
\node[pill, left=3pt of tp] (pc) {Prefix cache};
\node[pill, left=3pt of pc] (ch) {Chunks};
\node[pill, left=3pt of ch] (ba) {Batch};

\draw[flowa] (pr.south |- 0,-18) -- (pr.south |- 0,\yB);
\node[hint, anchor=east] at ($(pr.south |- 0,-23.5)+(-3.5,0)$) {determines bits};
\draw[depa] (283,-18) -- (283,\yB);
\node[hint, anchor=east] at (279.5,-23.5) {only affects speed};

\fill[pFamily!10] (\xFa,\yB) rectangle (\xFb,\rF);
\fill[pCross!12]  (\xCa,\yB) rectangle (\xCb,\rF);
\fill[pXv!10]     (\xXa,\yB) rectangle (\xXb,\rF);
\fill[tNeutral, rounded corners=3pt] (\xLa,\rA) rectangle (\xLb,\rF);
\foreach \yy in {\rA,\rB,\rC,\rD,\rE}
  \draw[cGrid, line width=0.5pt] (\xLa,\yy) -- (\xXb,\yy);
\draw[cText, line width=0.8pt, rounded corners=4.5pt] (\xS,\yB) rectangle (\xE,\yZ);

\node[chip, fill=cTitle, text=white, anchor=west] at (\xLa,\yB) {SamePath};
\node[chip, fill=pFamily] at ({(\xFa+\xFb)/2},\yB) {Family};
\node[chip, fill=pCross]  at ({(\xCa+\xCb)/2},\yB) {Cross};
\node[chip, fill=pXv]     at ({(\xXa+\xXb)/2},\yB) {XV};

\node[hint, text=cTitle, anchor=west] at (\xLa+3.5,\yH) {Numerics plan};
\node[hint, anchor=west] (tl) at (\xFa+4,\yH) {fewer trusted hardware operations, wider hardware reach};
\draw[trusta] ($(tl.east)+(5,0)$) -- (\xXb-4,\yH);

\node[anchor=west, align=left, inner sep=0pt, font=\sffamily\ovF] at (\xLa+3.5,{(\rA+\rB)/2})
  {\makebox[9.5pt][l]{\color{cText}\stepmark{1}}{\color{cTitle}\bfseries Sampling \&}\\[-0.6pt]
   \hspace*{9.5pt}{\color{cTitle}\bfseries Algorithm}\\[-0.2pt]
   \ovLeak{sampler mismatch}\\[-0.8pt]\ovLeak{tie-breaking}};
\ovRow{\rB}{\rC}{2}{Runtime}{all-reduce order}{backend selection}
\ovRow{\rC}{\rD}{3}{Kernels}{batch-shape splits}{per-GPU tiling}
\ovRow{\rD}{\rE}{4}{Compiler}{TF32 lowering}{FMA fusion}
\ovRow{\rE}{\rF}{5}{Hardware}{matrix-unit rounding}{special functions}

\ovBar{\xFa}{\xXb}{\lc{\rA}{\rB}{3}{0}}{pFamily}{Unified sampler \& log-prob path (decode + verify)}
\ovBar{\xCa}{\xXb}{\lc{\rA}{\rB}{3}{1}}{pCross}{Ordered MoE routing (fixed tie-breaking)}
\ovBar{\xXa}{\xXb}{\lc{\rA}{\rB}{3}{2}}{pXv}{Fixed-point top-k / top-p}

\ovBar{\xFa}{\xXb}{\lc{\rB}{\rC}{2}{0}}{pFamily}{Canonical schedule (prefill, decode, chunks, cache)}
\ovBar{\xFa}{\xXb}{\lc{\rB}{\rC}{2}{1}}{pFamily}{Fixed TP reduction order\sep Pinned backends}

\ovBar{\xFa}{\xXb}{\lc{\rC}{\rD}{5}{0}}{pFamily}{Batch-invariant kernels}
\ovBar{\xCa}{\xXb}{\lc{\rC}{\rD}{5}{1}}{pCross}{Exact int8 linear projections}
\ovBar{\xCa}{\xXb}{\lc{\rC}{\rD}{5}{2}}{pCross}{Ordered-FMA attention \& GDN dots}
\ovBar{\xXa}{\xXb}{\lc{\rC}{\rD}{5}{3}}{pXv}{Software special functions}
\ovBar{\xXa}{\xXb}{\lc{\rC}{\rD}{5}{4}}{pXv}{Fixed-point reductions}

\ovBar{\xFa}{\xXb}{\lc{\rD}{\rE}{3}{0}}{pFamily}{Disable implicit FMA fusion}
\ovBar{\xFa}{\xCb}{\lc{\rD}{\rE}{3}{1}}{pFamily}{Fixed-instruction normalization}
\ovBar{\xCa}{\xXb}{\lc{\rD}{\rE}{3}{2}}{pCross}{Block TF32 dot-product lowering}

\ovBar{\xFa}{\xFb}{\lc{\rE}{\rF}{3}{0}}{pFamily}{BF16 matrix units}
\ovBar{\xCa}{\xXb}{\lc{\rE}{\rF}{3}{0}}{pCross}{Exact integer matrix products}
\ovBar{\xFa}{\xCb}{\lc{\rE}{\rF}{3}{1}}{pFamily}{NVIDIA special functions\sep warp-width reductions}
\ovBar{\xFa}{\xXb}{\lc{\rE}{\rF}{3}{2}}{pFamily}{IEEE-754 basic arithmetic}

\draw[cMuted, line width=0.55pt, dash pattern=on 2.5pt off 2pt] (\xLa,\ySep) -- (\xXb,\ySep);

\node[pill, anchor=west] (e1) at (\xLa+4,\yX) {Tile shapes};
\node[pill, right=2.5pt of e1] (e2) {Weight layouts};
\node[pill, right=2.5pt of e2] (e5) {Kernel variants};
\begin{scope}[on background layer]
  \fill[panel] (\xLa,\yXt) rectangle ($(e5.east)+(4,0)$ |- 0,\yXb);
\end{scope}
\node[plab, text=cTitle] at (\xLa+3.5,\yXt-2.4) {Execution (constrained design space)};

\node[pill, draw=aFix, fill=tGreen, line width=0.75pt, font=\sffamily\ovS\bfseries, text=cTitle, anchor=west] (gate)
  at ($(e5.east)+(18,0)$) {{\color{aFix}\ding{51}}\,Check gates};
\node[hint, anchor=south west] at ($(gate.north west)+(-4,2.6)$) {operator\sep module\sep end-to-end};
\node[pill, fill=tNeutral2, anchor=east] (arch) at (\xXb,\yX) {Reference archive};
\draw[flowa] ($(e5.east)+(4,0)$) -- (gate.west);
\draw[depa] (arch.west) -- (gate.east);

\node[pill, fill=tNeutral, anchor=west] (g1) at (\xFa+2,\yG) {H100};
\node[pill, fill=tNeutral, right=2.5pt of g1] (g2) {H200};
\node[pill, fill=tNeutral, right=2.5pt of g2] (g3) {B200};
\node[pill, fill=tNeutral, right=2.5pt of g3] (g4) {RTX PRO 6000};
\node[pill, fill=tNeutral, right=6pt of g4] (g5) {A100};
\node[pill, fill=tNeutral, right=2.5pt of g5] (g6) {L40S};
\node[pill, fill=tNeutral, right=6pt of g6] (g7) {MI325X};
\node[pill, fill=tNeutral, right=2.5pt of g7] (g8) {MI300X};
\draw[flowa] (g3.north |- 0,\yZ) -- (g3.north);

\foreach \gn/\lv/\tc/\tl in {g4/1/pFamily/Family, g6/2/pCross/Cross, g8/3/pXv/XV}{
  \pgfmathsetmacro\yy{\yG-5-\lv*9.2}
  \draw[\tc, line width=1.4pt] (g1.west |- 0,\yy+2.6) -- (g1.west |- 0,\yy) -- (\gn.east |- 0,\yy) -- ++(0,2.6);
  \node[chip, fill=\tc, anchor=east, minimum height=8pt, text height=5pt, text depth=1.2pt]
    at ($(\gn.east |- 0,\yy)+(-3,0)$) {\tl};}

\fill[fill=tGreen, rounded corners=4pt] (\xLa,\yG+5.5) rectangle (\xLb-2,\yG-32.5);
\node[plab] at (\xLa+3.5,\yG+2.5) {{\upshape\color{aFix}\ding{51}}\,Bit-identical};
\node[pill, anchor=north west] (o1) at (\xLa+3.5,\yG-7) {Token IDs};
\node[pill, anchor=north west] (o2) at ($(o1.south west)+(0,-2.5)$) {FP32 log-probs};
\draw[flowa] (g1.west) -- (\xLb-2,\yG);

\draw[depa] (\xS,\yX) -- (7.5,\yX) |- (\xS-0.4,{(\rC+\rD)/2});
\node[hint, rotate=90] at (3.2,{(\rD+\rF)/2-6}) {Audit loop (on mismatch)};
\end{tikzpicture}%

%% file: sections/4_design.tex
\section{Runtime-Agnostic Serving}
\label{sec:design-runtime}

Achieving runtime-agnostic serving requires decoupling how each value is computed from how the serving runtime schedules and executes a request.
Across all three tiers, \sys enforces this separation by binding sampling and speculative verification (\S\ref{sec:design-sampling}), attention and recurrent schedules (\S\ref{sec:runtime-schedule}), and tensor-parallel reductions (\S\ref{sec:runtime-tp}) to logical coordinates of the request and model.
As these rules constrain only the arithmetic, existing serving optimizations remain available. The engine still batches dynamically, chunks prefill, reuses cached prefixes, drafts speculatively, and captures CUDA graphs.
\sys also reuses upstream deterministic components where they already satisfy the rules, namely SGLang's position-keyed sampler~\citep{sglang2025deterministic} and the batch-invariant operators of Thinking Machines Lab~\citep{tml2025batchinvariantops} (\S\ref{sec:runtime-kernels}).
Together, these rules establish \emph{row invariance}: the logits at an absolute position depend only on the tokens before it, bit for bit, on every serving path.

\subsection{\texorpdfstring{\layer{1}\ }{}Sampling, Speculative Verification, and MoE Routing}
\label{sec:design-sampling}

\paragraph{Idea.}
If the random sampling at position $t$ depends only on the request seed $s$ and on $t$, speculative verification reduces to guessing tokens and checking each guess against the token that standard decoding would sample.
The output is then independent of the drafter.

\paragraph{Position-keyed sampling.}
Standard decoding turns the logits $\ell_t$ into the token at position $t$ with a decision rule $D(\ell_t, s, t)$.
\sys uses SGLang's seeded Gumbel-max sampler as $D$.
For temperature $T > 0$, it computes $\log p_t = \log\operatorname{softmax}(\ell_t / T)$ through one shared operator, masks tokens outside the top-$k$ and top-$p$ set to $-\infty$, and returns
\begin{equation}
z_t = \arg\max_j \bigl(\log p_t(j) + g(s, t, j)\bigr),
\label{eq:gumbel}
\end{equation}
where $g(s,t,j)$ is Gumbel noise derived from an integer hash of the seed, the position, and the candidate index $j$.
By the Gumbel-max identity, $z_t$ is a sample from $p_t$ renormalized over the retained tokens, and the same seed always reproduces the same draw. The returned log-probability is $\log p_t(z_t)$, taken before the top-$k$/top-$p$ mask.
As the noise is addressed by position and is not consumed from a stream, $z_t$ does not depend on how many draws came before it or on the batch slot of the request.
For greedy decoding ($T = 0$), $D$ omits the noise and returns $\arg\max_j \ell_t(j)$ directly.

\paragraph{Why standard speculation breaks bit-exactness.}
Standard lossless speculative sampling~\citep{leviathan2023speculative,chen2023speculative} accepts a draft token $d \sim q$ with probability $\min(1, p(d)/q(d))$ and otherwise resamples from the normalized residual $(p-q)_+$.
Although this rule preserves the marginal target distribution $p$, the token emitted for a fixed seed depends on both the draft distribution $q$ and the number of random values consumed by earlier rejections.
Turning speculation on, changing the drafter, or changing the draft length therefore changes the output under the same seed.

\paragraph{Drafter-independent verification.}
\sys verifies speculative drafts using $D$ itself.
Given a committed prefix $y_{<t}$ and a candidate chain $(d_t, \dots, d_{t+k-1})$, one target forward pass computes the logits $\ell_\tau$ for positions $\tau \in \{t, \dots, t+k\}$; \sys then applies $D(\ell_\tau, s, \tau)$ to each row to obtain $z_t, \dots, z_{t+k}$.
Verification scans left to right and accepts $d_\tau$ if and only if $d_\tau = z_\tau$.
At the first mismatch, it commits $z_\tau$ and discards all subsequent rows so that KV cache entries and recurrent state advance only to the accepted length; if all $k$ drafts match, it also commits the bonus token $z_{t+k}$.
As this check never inspects the draft distribution $q$, it achieves drafter-invariant verification~\citep{daliri2024coupling} using the target's own sampler.

Under row invariance, every committed token matches standard decoding bit for bit.
Row $t$ conditions on the committed prefix $y_{<t}$, so $z_t$ is the standard-decoding token; each accepted draft gives the next row a standard-decoding prefix as well, up to and including the row of the first mismatch or the bonus row $t+k$.
The drafter therefore decides only how many tokens a target pass commits, and every path returns the FP32 $\log p_t$ computed inside $D$, so the returned log-probabilities are bit-identical as well.

\paragraph{MoE routing.}
The same logical indexing governs the discrete choices inside sparse MoE layers.
In \tiercross and \tierxv, \sys breaks router ties toward the lowest expert index and accumulates each token's expert outputs in fixed rank order, so the result depends neither on the top-$k$ implementation nor on the dispatch order.

\paragraph{What remains tunable.}
As neither the draft distribution $q$ nor the drafter's internal execution enters $D$, the entire draft model stays outside the numerics plan.
\sys is therefore compatible with mainstream speculative decoding methods, including MTP heads, EAGLE-3~\citep{li2025eagle3}, and block-diffusion drafters such as DFlash~\citep{chen2026dflash}.
Any drafter can run default non-deterministic kernels, vary draft length across rounds, or change drafting architectures for speed.
Determinism can come at a cost in acceptance rate, as verification cannot inspect $q$ to form the optimal rejection-sampling coupling.
For a greedy draft $d_t = \arg\max_j q_t(j)$, the acceptance probability is $p_t(d_t)$, matching standard speculative sampling with a deterministic draft.
When the drafter instead proposes with the target's noise, $d_t = \arg\max_j (\log q_t(j) + g(s, t, j))$, this coupled Gumbel drafting achieves an acceptance probability of at least $(1 - \delta)/(1 + \delta)$ for total-variation distance $\delta$ between $p_t$ and $q_t$~\citep{daliri2024coupling}, compared with $1 - \delta$ for standard speculative sampling.

\subsection{\texorpdfstring{\layer{2}\ }{}Attention and Recurrent Schedules}
\label{sec:runtime-schedule}

\input{figures/fig2_runtime_float}

\paragraph{Attention and GDN on absolute grids.}
Default serving engines partition a token's attention keys and recurrent state differently depending on whether that token is prefilled, extended from a cached prefix, decoded, or speculatively verified, which changes the floating-point reduction order across serving paths.
\sys eliminates this path dependence by aligning every block boundary to absolute token positions and fixing the merge order (Figure~\ref{fig:runtime-grids}a).
Attention keys are cut at multiples of 512, reduced in fixed 64-key tiles inside each block, and merged from left to right.
For GDN layers~\citep{yang2025gateddeltanet}, \sys replaces the usual mix of chunked prefill and recurrent decoding with one chunked schedule anchored at multiples of 64 tokens. An incomplete block is zero-padded to 64, and recurrent state is stored only at block boundaries.
Every serving path then reduces the same blocks in the same order.

\paragraph{What remains tunable.}
As these rules fix only block boundaries and merge order, dynamic batching, chunk sizes, and cache eviction stay unrestricted.
Each serving path can also choose its own kernel structure.
For attention, prefill executes every 512-token block and its left-to-right merge inside one fused kernel, whereas decoding and verification compute the blocks in parallel and run the merge in a second kernel.

\subsection{\texorpdfstring{\layer{2}\ }{}Tensor Parallelism}
\label{sec:runtime-tp}

\paragraph{Fixed $K$-grid and ordered all-reduce.}
Tensor parallelism splits the reduction dimension $K$ of each row-parallel layer (attention output, MLP down, and MoE down projections) across GPUs and adds the partial sums with an all-reduce.
The TP degree therefore decides where the sum is cut, and the all-reduce algorithm, which the library selects by topology and message size, decides the order of the additions.
\sys fixes both (Figure~\ref{fig:runtime-grids}b).
Every row-parallel $K$ dimension is partitioned into four logical cells $c_0, \dots, c_3$, and each cell is reduced independently and rounded once to BF16.
The four cells are then summed in FP32 as $(c_0 + c_1) + (c_2 + c_3)$ and rounded once more to BF16.
For any TP degree dividing 4, each GPU owns $4/\text{TP}$ complete cells and adds them locally, and an ordered all-reduce performs the remaining additions of the tree.
Column-parallel layers reduce the full $K$ locally on every GPU and need no rule.
\tiercross and \tierxv always enable the grid, whereas \tierfam enables it only when cross-TP bit-exactness is required, as computing and rounding separate cells adds modest overhead at $\text{TP}=1$ and $\text{TP}=2$.

\paragraph{What remains tunable.}
The communication transport, collective data movement, and compute--communication overlap inside each cell remain free to tune for throughput, as long as each cell produces identical BF16 bits and combines in the fixed tree order.

\subsection{\texorpdfstring{\layer{3}\ }{}Deterministic Kernels and Backend Dispatch}
\label{sec:runtime-kernels}

\paragraph{Batch-invariant kernels.}
Row invariance also requires that per-row operators never change their reduction order with batch size.
Default GEMM libraries choose tile shapes and reduction splits from the problem size, so this order changes with the batch~\citep{he2025defeating}.
The batch-invariant operators of Thinking Machines Lab already meet the requirement, as their GEMM reduces $K$ in fixed blocks through one sequential loop.
\sys reuses their GEMM for the linear layers of \tierfam and builds its attention, GDN, and MoE kernels under the same requirement.

\paragraph{Pinned dispatch.}
Even with deterministic kernels available, default engines switch backends across hardware.
For example, SGLang routes MoE layers to a different backend on Blackwell than on Hopper.
\sys permits such a selection only among kernels that produce the same bits.
Every other selection is fixed per tier.

\paragraph{What remains tunable.}
Within this pinned backend stack, execution choices that preserve reduction order are left open for performance tuning.
Both upstream operators and the per-GPU kernels in \S\ref{sec:hardware} are such choices.

\section{Hardware-Agnostic Arithmetic}
\label{sec:hardware}

Achieving hardware-agnostic serving requires building the entire forward pass from a trusted set of hardware operations that every target GPU executes identically.
As range widens from one GPU family to multiple generations and across vendors, this shared instruction set shrinks, forcing more of the arithmetic to move into software.
\sys tracks that shrinking boundary across three tiers, keeping native BF16 matrix units within one family (\S\ref{sec:hw-family}), rebuilding matrix products from exact integer arithmetic across NVIDIA generations (\S\ref{sec:hw-cross}), and reconstructing special functions and reductions from basic IEEE-754 operations across vendors (\S\ref{sec:hw-xv}).
Across all three tiers, \sys also prevents compiler lowering from rewriting the chosen arithmetic (\S\ref{sec:hw-compiler}), while leaving per-GPU kernel implementations free to specialize for throughput behind the check gates (\S\ref{sec:hw-execution}).

\subsection{\texorpdfstring{\layer{3}\,\layer{5}\ }{}Native BF16 Within One GPU Family (\tierfam)}
\label{sec:hw-family}

\paragraph{Idea.}
Across the Hopper and Blackwell GPUs we evaluate, BF16 matrix instructions return the same bits for the same reduction chain even as instruction interfaces and shared-memory capacities change across generations (\S\ref{sec:motivation-trust}).
\tierfam therefore retains native BF16 matrix units and achieves cross-GPU bit-exactness by fixing how kernels group and order their reduction chains.

\paragraph{Fixed accumulation structure.}
Each tensor-core instruction accumulates a fixed group of products in FP32, and a kernel chains many such instructions along the reduction dimension $K$.
As floating-point addition is non-associative, the final bits depend on how those instructions are grouped and ordered.
\tierfam fixes one accumulation structure across the entire family.
Dense linear layers chain $K$ sequentially in ascending order into a single FP32 accumulator (\S\ref{sec:runtime-kernels}), whereas sparse MoE layers, whose fused kernel adds each $K$-block's partial dot product separately, also pin the block width to 32 to freeze rounding boundaries.
Attention and GDN dot products likewise run on native matrix units inside the canonical schedules of \S\ref{sec:runtime-schedule}.
As every GPU in this tier is NVIDIA silicon, \tierfam also retains hardware special functions and 32-lane warp reductions.

\subsection{\texorpdfstring{\layer{3}\,\layer{5}\ }{}Exact Integer GEMMs Across GPU Generations (\tiercross)}
\label{sec:hw-cross}

\paragraph{Idea.}
Beyond a single GPU family, BF16 matrix units accumulate differently and can no longer be trusted (\S\ref{sec:motivation-trust}).
\tiercross replaces them with \texttt{int8}$\times$\texttt{int8}$\to$\texttt{int32} matrix products, which involve no rounding and are associative on modern GPUs, moving the order-dependent core of matrix multiplication into exact integer arithmetic.

\paragraph{Integer matrix product.}
Figure~\ref{fig:bal8} shows this construction, which we call \bal.
Inspired by Ozaki error-free transformations~\citep{ozaki2012errorfree,ootomo2024dgemm}, \bal partitions each linear projection $Y = AB$ into 128-wide $K$-blocks.
Within each block, every activation row and weight column computes an exact power-of-two exponent $e = \lfloor \log_2 \max_j |v_j| \rfloor$, scales entries to integers $q_j = \operatorname{trunc}(v_j \cdot 2^{21-e})$ with $|q_j| < 2^{22}$, and splits each integer into three balanced base-256 \texttt{int8} digit planes $(h, m, \ell) \in [-128, 127]^3$ satisfying $q_j = 2^{16}h + 2^{8}m + \ell$.
Letting $t_{xy}$ denote the exact 128-term \texttt{int8}$\times$\texttt{int8}$\to$\texttt{int32} dot product of activation plane $x$ and weight plane $y$, \bal evaluates eight of the nine products on integer tensor cores, omitting only $t_{\ell\ell}$, to form
\begin{equation}
  S = 2^{32}\,t_{hh} + 2^{24}\,(t_{hm} + t_{mh}) + 2^{16}\,(t_{h\ell} + t_{mm} + t_{\ell h}) + 2^{8}\,(t_{m\ell} + t_{\ell m}).
\label{eq:bal8}
\end{equation}
Every 128-term product $t_{xy}$ fits in \texttt{int32} without overflow, and \bal folds $S$ in exact integer arithmetic before rounding once to nearest IEEE FP32, scaling by the exact power of two $2^{e_a + e_b - 42}$, and accumulating across $K$-blocks in ascending order.
Everything before the FP32 conversion consists of exact scaling, truncation, and associative integer arithmetic, so every GPU obtains the same integer under any MMA instruction, tile shape, or internal accumulation tree. Everything after it is fixed-order IEEE-754 arithmetic.
For sparse MoE layers, grouped expert projections evaluate each token--expert row with the same \bal arithmetic.

\paragraph{Accuracy.}
\bal is an exactly specified approximation of the BF16 matrix product instead of a bit-identical copy of any single hardware BF16 unit.
Its numerical approximations are truncating operands that lie far below their block maximum and omitting the lowest-digit product $t_{\ell\ell}$.
On real Qwen3.5-4B activations across 13 layer types, \bal differs from the correctly rounded FP64-accumulated product on only 0.0026--0.019\% of outputs, compared with 0.0066--0.044\% for the native BF16 product.

\paragraph{Other dot products.}
The remaining dot products, in attention and GDN layers, run as FP32 fused multiply-add chains in ascending order, whose result IEEE-754 defines bit for bit.
\tiercross still trusts NVIDIA's special functions and warp reductions, which is why it stops at the vendor boundary.

\begin{figure}[t]
\centering
\input{figures/fig3_bal8}
\caption{\textbf{\bal integer matrix product for one 128-wide $K$-block.} Each operand splits into three balanced \texttt{int8} digit planes (\texttt{hi}, \texttt{mid}, \texttt{lo}, corresponding to $h, m, \ell$ in~\eqref{eq:bal8}) plus an exact block exponent; the dashed cell omits $t_{\ell\ell}$, and bold outlines mark the two FP32 roundings.}
\label{fig:bal8}
\end{figure}

\subsection{\texorpdfstring{\layer{3}\,\layer{5}\ }{}Special Functions and Reductions Across Vendors (\tierxv)}
\label{sec:hw-xv}

\paragraph{Idea.}
Across vendors, two more hardware behaviors stop agreeing (\S\ref{sec:motivation-trust}).
Operators that rely on approximate special-function instructions diverge between NVIDIA and AMD GPUs, and in-kernel floating-point reductions follow different trees across 32-lane NVIDIA warps and 64-lane AMD wavefronts.
\tierxv keeps the integer matrix products and FMA chains of \tiercross and rebuilds both from integer arithmetic and IEEE-754 basic operations (addition, multiplication, and fused multiply-add), which every GPU rounds identically.

\paragraph{Software special functions.}
\tierxv replaces hardware transcendental units with deterministic software routines built from basic IEEE-754 operations and explicit fused multiply-add instructions.
For base-2 exponential, it decomposes $x = n + f$ into an integer $n = \lfloor x + \tfrac{1}{2} \rfloor$ and a fraction $f \in [-\tfrac{1}{2}, \tfrac{1}{2}]$, then evaluates
\begin{equation}
  2^{x} \approx 2^{n}\, P_8(f),
\label{eq:xv-exp2}
\end{equation}
where $P_8$ is a degree-8 Horner polynomial and scaling by $2^{n}$ is exact.
Logarithms similarly extract the exponent and mantissa to evaluate a polynomial approximation.
Reciprocals, divisions, and reciprocal square roots instead start from a bit-level initial guess and run a fixed number of Newton--Raphson steps.
These routines are accurate to about 1--2\,ulp and produce bit-identical outputs on NVIDIA and AMD GPUs. \S\ref{sec:eval-accuracy} shows no measurable change in task accuracy.

\paragraph{Fixed-point reductions.}
A floating-point sum depends on the reduction tree that evaluates it, and that tree depends on lane width.
\tierxv therefore reduces in integers.
For terms $x_i$ with exact maximum exponent $e = \lfloor \log_2 \max_i |x_i| \rfloor$, it computes
\begin{equation}
  \operatorname{sum}(x) = 2^{-k}\,\operatorname{RN}\Bigl(\sum\nolimits_i \operatorname{trunc}\bigl(x_i\,2^{k}\bigr)\Bigr), \qquad k = 42 - e,
\label{eq:xv-sum}
\end{equation}
where the inner sum uses 64-bit signed integers and $\operatorname{RN}$ is a single rounding to FP32.
As integer addition is associative, any tree and any lane width give the same result.
The same fixed-point scheme serves normalization, softmax denominators, GDN prefix sums, and MoE routing.

\paragraph{RoPE and top-$k$/top-$p$ filtering.}
As RoPE tables computed on the GPU also differ across vendors, \tierxv constructs them once on the CPU in FP64, rounds them once to FP32, and applies rotations through explicit FMA instructions.
For top-$k$ and top-$p$ sampling, \tierxv replaces unstable GPU sorting and tree-dependent FP32 prefix sums with deterministic tie-breaking toward the lowest token index and 64-bit fixed-point cumulative sums, keeping cutoff boundaries bit-identical across vendors.

\subsection{\texorpdfstring{\layer{4}\ }{}Compiler Lowering}
\label{sec:hw-compiler}

\paragraph{Idea.}
Identical kernel source does not guarantee identical arithmetic across GPU generations, as compilers select and fuse instructions differently per target.
\sys guards compiler lowering with three rules so arithmetic expressions compile to identical operations across every GPU in a tier.

\paragraph{Disabling implicit FMA fusion.}
A compiler may fuse a multiplication and an addition into one fused multiply-add, which rounds once where the separate operations round twice.
Whether it does so depends on the target.
One GDN kernel, for example, compiles to an FMA chain on Hopper and to separate multiplications and additions on Blackwell.
All three tiers therefore disable implicit FP contraction in every deterministic kernel and write each intended FMA explicitly.

\paragraph{Fixed-instruction normalization.}
The same divergence appears in vendor kernels that \sys does not compile itself.
FlashInfer compiles its fused normalization kernel per architecture, and its Hopper and Blackwell builds sum squares with different instruction sequences.
\tierfam and \tiercross keep the Hopper build as the reference and run, on every other architecture, a portable kernel that reproduces its exact operation sequence, whereas \tierxv uses the fixed-point normalization of \S\ref{sec:hw-xv}.

\paragraph{Blocking TF32 dot-product lowering.}
The ordered FMA chains of \tiercross and \tierxv must stay on scalar instructions.
On the B200, however, Triton~3.7 silently lowers FP32 dot products with at least 64 rows to a TF32 matrix instruction whenever their operands were loaded as 16-bit values, which breaks the chain's accumulation order (\S\ref{sec:eval-cases}).
\sys intercepts such dot products on this architecture and issues them in 32-row blocks that remain on scalar FMA chains.

\subsection{\texorpdfstring{\layer{3}\ }{}Per-GPU Performance Tuning}
\label{sec:hw-execution}

\paragraph{Idea.}
Bit-exactness across GPUs does not require the same code on every GPU.
As the numerics plan constrains only reduction order and rounding points, each GPU architecture can still be tuned along three axes (tile shapes, weight layouts, and architecture-specific kernels), with the check gates of \S\ref{sec:overview} certifying bit-exactness before deployment.

\paragraph{Tile shapes.}
Output tile shapes and warp counts control how work maps to SMs without changing the $K$-reduction order.
\sys tunes tile tables independently for each GPU model and batch size, and when a fast tile exceeds a GPU's shared-memory capacity, it lowers only the software pipeline depth.

\paragraph{Weight layouts.}
For \bal linear layers, \sys pre-slices static BF16 weights once at model load time into three contiguous \texttt{int8} digit planes (3 bytes per parameter, 1.5$\times$ the BF16 checkpoint).
When memory is short, \sys instead keeps the BF16 weights and splits them inside the kernel.
This layout is slower, reaching 50--79\% of the plane layout's throughput across tested models and concurrencies on an H100.

\paragraph{Architecture-specific kernels.}
The reference kernels are written in Triton, which does not always emit the fastest instructions of an architecture.
\sys therefore re-implements its most expensive kernels per architecture with the same arithmetic.
On the B200, Triton~3.7 compiles integer dot products to an older matrix instruction.
A hand-written kernel that targets Blackwell's native integer matrix unit shortens the linear layers of Qwen3-8B by 34\% at a batch of 64 tokens and by 70\% at 4,096 tokens.
On the MI325X, combining the plane layout with tuned HIP implementations of \bal, attention, and GDN lifts end-to-end throughput by 1.66--2.33$\times$ across our four models while passing all 1,656 AMD operator checks bit for bit.

%% file: figures/fig2_runtime_float.tex
\begin{figure}[t]
\centering
\input{figures/fig2_runtime_grids}
\caption{\textbf{Logical coordinate grids decouple arithmetic order from serving paths and tensor parallelism (\S\ref{sec:runtime-schedule}--\S\ref{sec:runtime-tp}).} \textbf{(a)}~Vertical boundaries at multiples of $B$ ($512$ keys for attention, $64$ tokens for GDN) force prefill, extend, decode, and verification onto the same left-to-right reduction order. \textbf{(b)}~Cutting row-parallel $K$ into four fixed BF16 cells forces $\text{TP} \in \{1,2,4\}$ through the same FP32 binary tree $(c_0+c_1)+(c_2+c_3)$.}
\label{fig:runtime-grids}
\end{figure}

%% file: figures/fig2_runtime_grids.tex
\def\rgH{\fontsize{7.5}{8.4}\selectfont}%
\def\rgF{\fontsize{7.0}{8.0}\selectfont}%
\def\rgS{\fontsize{6.5}{7.4}\selectfont}%
\begin{tikzpicture}[x=1pt, y=1pt, line cap=round, line join=round,
  every node/.style={text=cText, font=\sffamily\rgF},
  pbox/.style={draw=cGrid, line width=0.65pt, fill=white, rounded corners=3.5pt},
  bar/.style={draw=cText!75, line width=0.5pt, rounded corners=1.5pt,
    minimum height=12pt, inner sep=0pt, align=center, font=\sffamily\rgS},
  opnode/.style={circle, draw=cText, line width=0.6pt, fill=white,
    minimum size=10pt, inner sep=0pt, font=\sffamily\bfseries\rgS, text=cTitle},
  outbox/.style={draw=aFix, line width=0.72pt, fill=tGreen, rounded corners=2.4pt,
    inner xsep=4pt, inner ysep=2pt, align=center, font=\sffamily\rgS, text=cTitle},
  flow/.style={-{Stealth[length=3.2pt, width=2.4pt]}, draw=cText, line width=0.58pt},
  gridline/.style={draw=aNavy2!55, line width=0.55pt, dash pattern=on 2pt off 1.5pt},
  tick/.style={font=\sffamily\bfseries\rgS, text=aNavy2, inner sep=0pt},
  note/.style={font=\sffamily\rgS\itshape, text=cMuted, inner sep=0pt},
]

\draw[pbox] (0, 0) rectangle (204, 138);
\begin{scope}
  \clip[rounded corners=3.5pt] (0, 0) rectangle (204, 138);
  \fill[tNeutral2] (0, 124) rectangle (204, 138);
\end{scope}
\draw[cGrid, line width=0.55pt] (0, 124) -- (204, 124);
\node[anchor=west, font=\sffamily\bfseries\rgH, text=cTitle] at (7, 131)
  {(a) Absolute sequence grid (\S\ref{sec:runtime-schedule})};

\node[tick, anchor=south] at (52, 113.5) {0};
\node[tick, anchor=south] at (100, 113.5) {$B$};
\node[tick, anchor=south] at (148, 113.5) {$2B$};
\node[font=\sffamily\rgS, text=cTitle, anchor=south, inner sep=0pt] at (178, 113.5) {$t$};
\node[tick, anchor=south] at (196, 113.5) {$3B$};

\draw[gridline] (52, 62) -- (52, 111.5);
\draw[gridline] (100, 62) -- (100, 111.5);
\draw[gridline] (148, 62) -- (148, 111.5);
\draw[gridline] (196, 62) -- (196, 111.5);

\node[anchor=west, align=left, font=\sffamily\rgS, text=cTitle, inner sep=0pt] at (7, 101.5)
  {Prefill /\\extend};
\fill[tBlue!75, rounded corners=1.5pt] (52, 95) rectangle (99, 108);
\draw[cText!80, line width=0.5pt, rounded corners=1.5pt] (52, 95) rectangle (99, 108);
\node[font=\sffamily\rgS, text=cTitle] at (75.5, 101.5) {Block 0};

\fill[tBlue!75, rounded corners=1.5pt] (101, 95) rectangle (147, 108);
\draw[cText!80, line width=0.5pt, rounded corners=1.5pt] (101, 95) rectangle (147, 108);
\node[font=\sffamily\rgS, text=cTitle] at (124, 101.5) {Block 1};

\fill[tBlue!45, rounded corners=1.5pt] (149, 95) rectangle (178, 108);
\draw[cText!80, line width=0.5pt, rounded corners=1.5pt] (149, 95) rectangle (178, 108);
\node[font=\sffamily\rgS, text=cTitle] at (163.5, 101.5) {to $t$};

\node[anchor=west, align=left, font=\sffamily\rgS, text=cTitle, inner sep=0pt] at (7, 76.5)
  {Decode /\\verify};
\fill[tNeutral2, rounded corners=1.5pt] (52, 70) rectangle (99, 83);
\draw[cText!65, line width=0.5pt, rounded corners=1.5pt] (52, 70) rectangle (99, 83);
\node[font=\sffamily\rgS, text=cMuted] at (75.5, 76.5) {cached};

\fill[tNeutral2, rounded corners=1.5pt] (101, 70) rectangle (147, 83);
\draw[cText!65, line width=0.5pt, rounded corners=1.5pt] (101, 70) rectangle (147, 83);
\node[font=\sffamily\rgS, text=cMuted] at (124, 76.5) {cached};

\fill[tPeach!75, rounded corners=1.5pt] (149, 70) rectangle (178, 83);
\draw[cText!80, line width=0.5pt, rounded corners=1.5pt] (149, 70) rectangle (178, 83);
\node[font=\sffamily\rgS, text=cTitle] at (163.5, 76.5) {active};

\fill[tNeutral, rounded corners=1.5pt] (179.5, 70) rectangle (196, 83);
\draw[cMuted!80, line width=0.45pt, dash pattern=on 1.8pt off 1.4pt, rounded corners=1.5pt]
  (179.5, 70) rectangle (196, 83);
\node[font=\sffamily\rgS\itshape, text=cMuted] at (187.7, 76.5) {pad};

\draw[cText!55, line width=0.55pt, dash pattern=on 3pt off 2pt] (7, 63) -- (197, 63);
\node[note, anchor=west] at (7, 54.5) {Fixed order};

\node[opnode] (a1) at (124, 43.5) {$\oplus$};
\node[opnode] (a2) at (163.5, 43.5) {$\oplus$};
\draw[flow] (75.5, 63) |- (a1.west);
\draw[flow] (124, 63) -- (a1.north);
\draw[flow] (a1.east) -- (a2.west);
\draw[flow] (163.5, 63) -- (a2.north);
\draw[flow] (a2.east) -| (186, 24.5);

\node[outbox, minimum width=188pt, minimum height=19.5pt] at (102, 14.75)
  {{\bfseries Identical L$\to$R reduction across all paths}\\[-0.8pt]
   {\rgS Attention ($B = 512$ keys) \,$\cdot$\, GDN ($B = 64$ tokens)}};

\draw[pbox] (213, 0) rectangle (397, 138);
\begin{scope}
  \clip[rounded corners=3.5pt] (213, 0) rectangle (397, 138);
  \fill[tNeutral2] (213, 124) rectangle (397, 138);
\end{scope}
\draw[cGrid, line width=0.55pt] (213, 124) -- (397, 124);
\node[anchor=west, font=\sffamily\bfseries\rgH, text=cTitle] at (220, 131)
  {(b) TP-invariant $K$-grid (\S\ref{sec:runtime-tp})};

\node[tick, anchor=south] at (263.5, 113.5) {$c_0$};
\node[tick, anchor=south] at (300.5, 113.5) {$c_1$};
\node[tick, anchor=south] at (337.5, 113.5) {$c_2$};
\node[tick, anchor=south] at (374.5, 113.5) {$c_3$};
\node[note, anchor=south west] at (220, 113.5) {BF16};

\draw[gridline] (282, 65) -- (282, 111.5);
\draw[gridline] (319, 65) -- (319, 111.5);
\draw[gridline] (356, 65) -- (356, 111.5);

\node[anchor=west, font=\sffamily\bfseries\rgS, text=cTitle, inner sep=0pt] at (220, 104) {TP=1};
\node[bar, fill=tBlue!65, minimum width=144pt, anchor=west] at (247, 104)
  {GPU 0 (all 4 cells)};

\node[anchor=west, font=\sffamily\bfseries\rgS, text=cTitle, inner sep=0pt] at (220, 88.5) {TP=2};
\node[bar, fill=tPeach!65, minimum width=70pt, anchor=west] at (247, 88.5) {GPU 0};
\node[bar, fill=tPeach!65, minimum width=70pt, anchor=west] at (321, 88.5) {GPU 1};

\node[anchor=west, font=\sffamily\bfseries\rgS, text=cTitle, inner sep=0pt] at (220, 73) {TP=4};
\node[bar, fill=tLavender, minimum width=33pt, anchor=west] at (247, 73) {G0};
\node[bar, fill=tLavender, minimum width=33pt, anchor=west] at (284, 73) {G1};
\node[bar, fill=tLavender, minimum width=33pt, anchor=west] at (321, 73) {G2};
\node[bar, fill=tLavender, minimum width=33pt, anchor=west] at (358, 73) {G3};

\draw[cText!55, line width=0.55pt, dash pattern=on 3pt off 2pt] (220, 63) -- (391, 63);
\node[note, anchor=west, align=left] at (220, 50) {FP32\\tree};

\node[opnode] (p01) at (282, 51.5) {$+$};
\node[opnode] (p23) at (356, 51.5) {$+$};
\node[opnode] (proot) at (319, 38) {$+$};

\draw[flow] (263.5, 63) |- (p01.west);
\draw[flow] (300.5, 63) |- (p01.east);
\draw[flow] (337.5, 63) |- (p23.west);
\draw[flow] (374.5, 63) |- (p23.east);
\draw[flow] (p01.south) |- (proot.west);
\draw[flow] (p23.south) |- (proot.east);

\node[outbox, minimum width=168pt, minimum height=19.5pt] (tpout) at (305, 14.75)
  {{\bfseries $(c_0 + c_1) + (c_2 + c_3)$}\\[-0.8pt]
   {\rgS Bit-identical across TP degrees}};
\draw[flow] (proot.south) -- (319, 24.5);
\node[note, anchor=west] at (325, 29.5) {1$\times$ BF16};

\end{tikzpicture}%

%% file: figures/fig3_bal8.tex
\def\bfH{\fontsize{7.5}{8.4}\selectfont}%
\begin{tikzpicture}[sp, x=1pt, y=1pt, text=cText, draw=cText,
    box/.append style={draw=cText, line width=0.6pt, text=cText},
    inb/.style={box, fill=tNeutral2},
    intb/.style={box, fill=pCross!35},
    expb/.style={box, fill=tNeutral2},
    fpb/.style={box, fill=tNeutral},
    rndb/.style={box, fill=white, draw=cText, line width=1.2pt},
    flow/.append style={draw=cText, line width=0.6pt},
    dep/.append style={draw=cMuted, line width=0.6pt},
    pbox/.style={draw=cGrid, line width=0.65pt, fill=white, rounded corners=3.5pt},
    phead/.style={font=\sffamily\bfseries\bfH, text=cTitle, inner sep=0pt, anchor=west}]
  \def\cw{18}   %
  \def\ch{12}   %
  \def\Xo{88}   %
  \def\Yo{0}    %
  \def\ym{-18}  %
  \def\yT{35}   %
  \def\yH{22}   %
  \def\yB{-58}  %
  \colorlet{gridLine}{white}
  \node[inb, minimum width=52pt] (w) at (\Xo-60, \Yo+10) {Weights};
  \node[inb, minimum width=52pt] (a) at (\Xo-60, \ym)    {Activations};
  \draw[fill=pCross!35, draw=cText, line width=0.6pt, rounded corners=3pt]
       (\Xo, \Yo+4) rectangle (\Xo+3*\cw, \Yo+4+\ch);
  \foreach \i in {1,2} \draw[gridLine, line width=0.8pt] (\Xo+\i*\cw, \Yo+4.4) -- (\Xo+\i*\cw, \Yo+3.6+\ch);
  \foreach \d [count=\i from 0] in {hi,mid,lo}
    \node[font=\sffamily\footnotesize, inner sep=0pt, text=cText] at (\Xo+\i*\cw+0.5*\cw, \Yo+10) {\d};
  \node[expb, anchor=west, minimum height=\ch pt, inner xsep=3.5pt, inner ysep=0pt,
        rounded corners=3pt] (we) at (\Xo+3*\cw+4, \Yo+10) {exponent};
  \draw[fill=pCross!35, draw=cText, line width=0.6pt, rounded corners=3pt]
       (\Xo-4-\cw, \Yo-3*\ch) rectangle (\Xo-4, \Yo);
  \foreach \i in {1,2} \draw[gridLine, line width=0.8pt] (\Xo-3.6-\cw, \Yo-\i*\ch) -- (\Xo-4.4, \Yo-\i*\ch);
  \foreach \d [count=\i from 0] in {hi,mid,lo}
    \node[font=\sffamily\footnotesize, inner sep=0pt, text=cText] at (\Xo-4-0.5*\cw, \Yo-\i*\ch-0.5*\ch) {\d};
  \node[expb, anchor=west, minimum height=\ch pt, inner xsep=3.5pt, inner ysep=0pt,
        rounded corners=3pt] (ae) at (\Xo-4-\cw, \Yo-3*\ch-4-0.5*\ch) {exponent};
  \draw[draw=cText, line width=0.6pt, rounded corners=3pt, fill=pCross!35]
       (\Xo, \Yo-3*\ch) [sharp corners] -- (\Xo+2*\cw, \Yo-3*\ch) -- (\Xo+2*\cw, \Yo-2*\ch)
       -- (\Xo+3*\cw, \Yo-2*\ch) [rounded corners=3pt] -- (\Xo+3*\cw, \Yo) -- (\Xo, \Yo) -- cycle;
  \draw[draw=cMuted, line width=0.6pt, dash pattern=on 1.5pt off 1.2pt, fill=tNeutral]
       (\Xo+2*\cw, \Yo-3*\ch) [rounded corners=3pt] -- (\Xo+3*\cw, \Yo-3*\ch) [sharp corners]
       -- (\Xo+3*\cw, \Yo-2*\ch) -- (\Xo+2*\cw, \Yo-2*\ch) -- cycle;
  \foreach \i in {1,2} \draw[gridLine, line width=0.8pt] (\Xo+\i*\cw, \Yo-0.4) -- (\Xo+\i*\cw, \Yo-2*\ch);
  \draw[gridLine, line width=0.8pt] (\Xo+\cw, \Yo-2*\ch) -- (\Xo+\cw, \Yo-3*\ch+0.4);
  \foreach \i in {1,2} \draw[gridLine, line width=0.8pt] (\Xo+0.4, \Yo-\i*\ch) -- (\Xo+2*\cw, \Yo-\i*\ch);
  \draw[gridLine, line width=0.8pt] (\Xo+2*\cw, \Yo-\ch) -- (\Xo+3*\cw-0.4, \Yo-\ch);
  \coordinate (gE) at (\Xo+3*\cw, \ym);
  \node[intb, anchor=west, minimum width=52pt] (sum) at (\Xo+3*\cw+10, \ym) {Integer sum};
  \node[rndb, anchor=west] (rnd) at ($(sum.east)+(20pt,0)$) {Round};
  \node[fpb, anchor=west] (scl) at ($(rnd.east)+(9pt,0)$) {Scale};
  \node[rndb, anchor=west] (acc) at ($(scl.east)+(9pt,0)$) {Add in block order};
  \draw[flow] (w.east) -- (\Xo-2, \Yo+10);
  \draw[flow] (a.east) -- (\Xo-4-\cw-1.5, \ym);
  \draw[flow] (gE) -- (sum.west);
  \draw[flow] (sum.east) -- (rnd.west);
  \draw[flow] (rnd.east) -- (scl.west);
  \draw[flow] (scl.east) -- (acc.west);
  \draw[dep] (we.east) -| (scl.north);
  \draw[dep] (ae.east) -| (scl.south);
  \coordinate (L0) at (\Xo-4-\cw-6, \yB);
  \coordinate (L1) at ($(sum.east |- 0,\yT)+(6pt,0)$);
  \coordinate (R0) at ($(rnd.west |- 0,\yB)+(-6pt,0)$);
  \coordinate (R1) at ($(acc.east |- 0,\yT)+(6pt,0)$);
  \begin{scope}[on background layer]
    \foreach \p/\q in {L0/L1, R0/R1} {
      \draw[pbox] (\p) rectangle (\q);
      \begin{scope}
        \clip[rounded corners=3.5pt] (\p) rectangle (\q);
        \fill[tNeutral2] (\p |- 0,\yH) rectangle (\q);
      \end{scope}
      \draw[cGrid, line width=0.55pt] (\p |- 0,\yH) -- (\q |- 0,\yH);
      \draw[pbox, fill=none] (\p) rectangle (\q);
    }
  \end{scope}
  \node[phead] at ($(L0 |- 0,\yH)+(7pt,6.5pt)$) {Exact integers, any order};
  \node[phead] at ($(R0 |- 0,\yH)+(7pt,6.5pt)$) {FP32, fixed order};
\end{tikzpicture}

%% file: sections/6_eval.tex
\section{Evaluation}
\label{sec:eval}

We evaluate \sys around three questions.
First, are outputs bit-identical when runtime features and hardware change (\S\ref{sec:eval-identity})?
Second, does the planned arithmetic change model accuracy, and by how much (\S\ref{sec:eval-accuracy})?
Third, how much throughput does each tier cost, and how does \sys compare with existing deterministic modes (\S\ref{sec:eval-cost})?
We then describe the failures we met on new GPUs and how the check gates located them (\S\ref{sec:eval-cases}).

\subsection{Experimental Setup}
\label{sec:eval-setup}

\paragraph{Implementation.}
\sys is implemented as a fork of SGLang~v0.5.21~\citep{zheng2024sglang}, adding roughly 17,900 lines of Python, Triton, CUDA, HIP, and CuTe DSL code.

\paragraph{Hardware.}
We use six NVIDIA GPU models, A100 (Ampere), L40S (Ada), H100 and H200 (Hopper), and B200 and RTX PRO~6000 (Blackwell), and two AMD GPU models, MI325X and MI300X (CDNA3). Multi-GPU runs use four H200s or two RTX PRO~6000s.

\paragraph{Models and workloads.}
We serve four unmodified BF16 checkpoints spanning three model architectures: Qwen3-8B (dense), Qwen3.5-4B and Qwen3.8-27B (GDN hybrids), and Qwen3.6-35B-A3B (GDN hybrid with sparse MoE)~\citep{qwen3_2025,qwen35_4b_card,qwen38_27b_card,qwen36_moe_card}.
For speculative decoding, we evaluate three drafting schemes, using the built-in MTP heads on the three GDN models, an EAGLE-3 draft model~\citep{li2025eagle3} on Qwen3-8B, and a 16-token DFlash block drafter~\citep{chen2026dflash} on Qwen3.5-4B.
A \emph{standard run} sends 64 requests, 16 prompts with four seeds each (32 requests and 8 prompts for the two larger models), and samples 512 tokens per request at temperature 1.0.
Prompts come from GSM8K~\citep{cobbe2021gsm8k} and HumanEval~\citep{chen2021humaneval} for Qwen3-8B and from MATH~\citep{hendrycks2021math} for the other models.
The \emph{evaluation pool} is the 1,819 problems of MATH-500~\citep{lightman2023verify} and the GSM8K test set, with one seeded sample per problem, up to 4,096 new tokens, and each model's recommended sampling settings (temperature 0.6 or 0.7 with top-$k$ and top-$p$).

\paragraph{Metric and references.}
Two responses are bit-identical when all token IDs and all 32 bits of every FP32 log-probability are equal.
We write $a/b$ when $a$ of $b$ responses are bit-identical to their reference.
\tierfam and \tiercross runs are compared with reference archives recorded on H100, and \tierxv runs with archives recorded on MI325X.

\paragraph{Baselines.}
We compare with default SGLang and SGLang's deterministic mode~\citep{sglang2025deterministic}, both at v0.5.21, and with vLLM~0.34's batch-invariant mode~\citep{vllm2026batchinvariance}. Throughput is output tokens per second at $c$ concurrent requests, with 512 new tokens per request.

\subsection{Bit-Exactness Across Runtime Features and Hardware}
\label{sec:eval-identity}

\input{tables/table4}

Under the final numerics plan, every response we compared across GPUs is bit-identical to its reference.
Table~\ref{tab:cross-matrix}(a) counts 13,881 comparisons by tier and GPU, and Table~\ref{tab:cross-matrix}(b) details the \tierxv runs on three GPUs by runtime feature.
For contrast, default SGLang reproduces none of the 1,819 evaluation-pool responses between H200 and MI325X, for either Qwen3-8B or Qwen3.5-4B.

\paragraph{Across hardware.}
\tierfam covers Hopper and Blackwell, and H200, B200, and RTX PRO~6000 reproduce its H100 archive (416/416).
\tiercross adds Ampere and Ada, and A100 and L40S reproduce its H100 archive together with the three GPUs above (1,128/1,128).
\tierxv adds a second vendor, and all six NVIDIA GPU models and a second AMD GPU, MI300X, reproduce the MI325X archive (12,337/12,337).
Counts differ across cells because the GPUs ran different subsets of models and features.
B200 covers all four models in every tier, and H100, H200, and MI300X cover all four under \tierxv.
The remaining cells cover Qwen3-8B and Qwen3.5-4B, with two exceptions.
\tiercross on A100 also covers Qwen3.8-27B, and \tiercross on H200 covers Qwen3-8B only.

\paragraph{Across runtime features.}
Table~\ref{tab:cross-matrix}(b) shows that \tierxv preserves cross-vendor parity across every tested runtime feature on H100, H200, and B200.
Speculative decoding reproduces the MI325X archive across all three drafting schemes, spanning MTP on the GDN models, EAGLE-3 on Qwen3-8B, and DFlash on Qwen3.5-4B, where H100 with DFlash directly matches the non-speculative MI325X archive (64/64).
Cold and warm prefix caching (256/256 per GPU), top-$k$/top-$p$ sampling (128/128), and 1,024-token generation (32/32) all match identically, and 4,096-token evaluation runs reproduce all 1,819 Qwen3.5-4B responses on both H200 and B200 (plus 256 Qwen3-8B and 128 Qwen3.5-4B responses on H100).
Multi-GPU execution preserves the exact same bit stream, with four H200s at $\text{TP}=2$ (288/288) and $\text{TP}=4$ (224/224) matching single-GPU MI325X, and two RTX PRO~6000s at $\text{TP}=2$ matching their single-GPU archives under both \tiercross (32/32) and \tierxv (64/64).

\paragraph{Batching and speculation invariance.}
Beyond cross-GPU archives, paired same-GPU runs confirm invariance to dynamic batching and to toggling speculation.
On H100, varying concurrency between $c=64$ and $c=8$ preserves every token ID and FP32 log-probability across all 16 shared requests for every model and tier (and between $c=1$ and $c=128$ across 4/4 requests on Qwen3-8B); the same batch invariance holds on AMD MI325X under top-$k$/top-$p$ sampling (64/64 between $c=64$ and $c=8$).
With top-$k$ and top-$p$ filtering active on H100, turning speculation on or off leaves every bit unchanged across all three drafting schemes, passing 64/64 per tier on Qwen3.5-4B under both MTP and DFlash, as well as on Qwen3-8B under EAGLE-3 (64/64) and on Qwen3.8-27B and Qwen3.6-35B-A3B under MTP (32/32 each) in \tierfam and \tierxv.

\subsection{Accuracy and Numerical Fidelity}
\label{sec:eval-accuracy}

\input{tables/table6}

\begin{figure}[t]
\centering
\includegraphics[width=\linewidth]{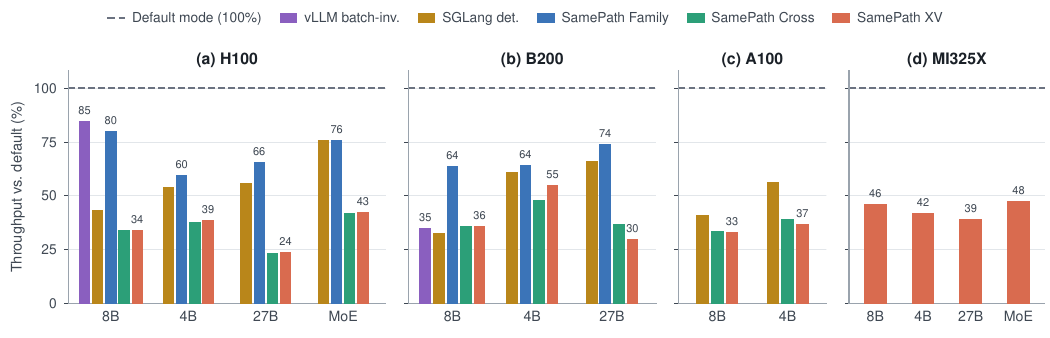}
\caption{\textbf{End-to-end throughput at $c=64$ without speculative decoding, normalized to each engine's default mode on the same GPU.}
Panels~(a)--(d) compare steady-state throughput across four GPU architectures and up to four models per GPU.}
\label{fig:tput-c64}
\end{figure}

\paragraph{Benchmark stability and task accuracy.}
Table~\ref{tab:accuracy}(a) shows that under default SGLang, benchmark scores depend on the serving GPU.
Moving between H200 and MI325X flips 68 MATH-500 and 103 GSM8K verdicts on Qwen3-8B (shifting MATH-500 from 55.0\% to 48.6\%) and flips 37 MATH-500 and 54 GSM8K verdicts on Qwen3.5-4B (shifting MATH-500 from 84.8\% to 87.8\%).
Under \tierxv, the GPUs we compared produce the same responses and therefore one score with zero flips.
We verified this across MI325X, H200, and B200 on all 1,819 Qwen3.5-4B problems and between MI325X and H100 on the first 256 Qwen3-8B problems.
Enforcing this invariance does not measurably degrade task accuracy.
On MI325X, Qwen3.5-4B scores 87.2\% under \tierxv versus 87.8\% under default SGLang on MATH-500 ($-0.6$\,pp, 95\% CI $[-3.1, +1.9]$) and 93.5\% versus 94.0\% on GSM8K.
On Qwen3-8B MATH-500, \tierxv scores 54.0\% versus 48.6\% on default MI325X and 55.0\% on default H200.
These scores track the share of responses that reach the 4,096-token limit (46.0\%, 51.2\%, and 45.0\%), so we do not read the difference as an accuracy gain.

\paragraph{Numerical fidelity against FP32.}
To check whether \bal or the software special functions introduce numerical drift that sampling variance would mask, Table~\ref{tab:accuracy}(b) measures the teacher-forced log-probability error $|\Delta \log p|$ against HuggingFace Transformers in FP32 (with TF32 disabled and FP64 log-softmax).
Every configuration scores the same 64 sequences of 1,024 tokens per model on H100.
On Qwen3-8B, every tier is statistically indistinguishable from default SGLang (\tierxv differs by $-0.3\%$, 95\% CI $[-2.0\%, +1.5\%]$).
On Qwen3.5-4B, \tierfam ($-0.1\%$) and \tiercross ($+1.2\%$) likewise stay within noise, while \tierxv shows a small $+2.8\%$ relative increase (95\% CI $[+1.1\%, +4.6\%]$), amounting to roughly $1.5 \times 10^{-4}$ per token above default SGLang's $5.50 \times 10^{-3}$ baseline.
We attribute this increase to the software special functions inside the GDN gates (\S\ref{sec:hw-xv}), and it causes no measurable shift in benchmark accuracy.

\subsection{Throughput}
\label{sec:eval-cost}

\begin{figure}[t]
\centering
\includegraphics[width=\linewidth]{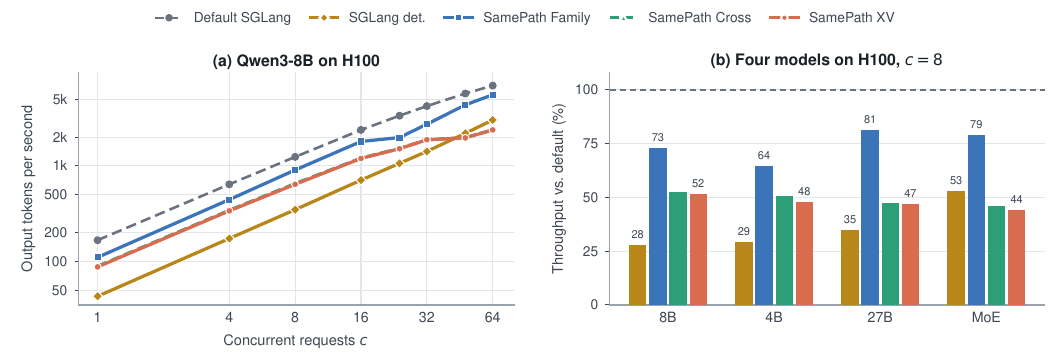}
\caption{\textbf{Concurrency scaling and low-concurrency throughput on H100.}
(a)~Steady-state output throughput of Qwen3-8B from $c=1$ to $c=64$ on log--log axes; the \tiercross and \tierxv curves overlap.
(b)~Throughput relative to default SGLang across all four models at $c=8$.}
\label{fig:tput-sweep}
\end{figure}

\paragraph{End-to-end throughput across models and architectures.}
Figure~\ref{fig:tput-c64} shows steady-state throughput at $c=64$ concurrent requests with 512 new tokens each, across four models and four GPU architectures.
\tierfam retains 60--80\% of default SGLang on H100 (Figure~\ref{fig:tput-c64}a) and 64--74\% on B200 (Figure~\ref{fig:tput-c64}b), matching or exceeding SGLang's deterministic mode on all four H100 models and on B200 8B, 4B, and 27B.
\tiercross retains 34--42\% on H100 (falling to 24\% on Qwen3.8-27B where 94\,GB memory leaves no headroom for pre-sliced digit planes), 36--48\% on B200, and 34--39\% on A100 (Figure~\ref{fig:tput-c64}c).
Moving from NVIDIA-only \tiercross to cross-vendor \tierxv adds almost no overhead, staying within about 2 percentage points of \tiercross across every model on H100 and A100.
On B200, \tierxv retains 36\% on Qwen3-8B (3,991\,tok/s) and 55\% on Qwen3.5-4B (4,694\,tok/s), while on AMD MI325X (Figure~\ref{fig:tput-c64}d) \tierxv retains 39--48\% across all four models (3,375\,tok/s on 8B, 3,596 on 4B, 918 on 27B, and 1,801 on MoE).
At $c=64$, SGLang's deterministic mode is faster than \tiercross and \tierxv on most models, and Figure~\ref{fig:tput-sweep} shows that this order reverses at lower concurrency.

\paragraph{Comparison with external deterministic baselines.}
Figure~\ref{fig:tput-c64}(a) and~(b) compare \sys against vLLM~0.34's batch-invariant mode and SGLang's deterministic mode on Qwen3-8B.
On H100, vLLM's batch-invariant mode retains 85\% of default vLLM (3,492 vs.\ 4,119\,tok/s), similar to \tierfam at 80\% of default SGLang (5,565 vs.\ 6,940\,tok/s).
On B200, however, it drops to 35\% (4,227 vs.\ 11,997\,tok/s) and disagrees with its own H100 outputs on all 64 responses.
In our H100 runs, it also failed to start on the GDN models Qwen3.5-4B and Qwen3.6-35B-A3B.
By contrast, \tierfam retains 64\% on B200 (7,075\,tok/s) while matching H100 across all four models, and cross-vendor \tierxv reaches 3,991\,tok/s against 3,632\,tok/s for SGLang's deterministic mode.

\paragraph{Concurrency scaling and low-concurrency efficiency.}
Figure~\ref{fig:tput-sweep} shows how deterministic overhead shifts with concurrency on H100.
On Qwen3-8B (Figure~\ref{fig:tput-sweep}a), \tierfam stays 1.84--2.60$\times$ faster than SGLang's deterministic mode across every concurrency from $c=1$ to $c=64$ (110 vs.\ 43\,tok/s at $c=1$, 907 vs.\ 348 at $c=8$, and 5,565 vs.\ 3,026 at $c=64$).
Cross-vendor \tierxv outperforms SGLang's deterministic mode by 1.33--2.03$\times$ at low and moderate concurrencies ($c \le 32$, reaching 88 vs.\ 43\,tok/s at $c=1$, 642 vs.\ 348 at $c=8$, and 1,882 vs.\ 1,419 at $c=32$), while NVIDIA-only \tiercross tracks it within 2\%.
Both dip below SGLang's deterministic mode only once H100 \texttt{int8} compute saturates at $c \ge 48$ (0.79$\times$ at $c=64$).
At low concurrency ($c=8$, Figure~\ref{fig:tput-sweep}b), decode is largely bound by memory bandwidth, and pre-sliced digit planes fit in memory for the three non-MoE models. Qwen3.6-35B-A3B keeps its expert weights in BF16 and splits them into digits at use.
\tierfam retains 64--81\% of default SGLang, and cross-vendor \tierxv retains 44--52\%, outperforming SGLang's deterministic mode on Qwen3-8B (1.84$\times$), Qwen3.5-4B (1.64$\times$), and Qwen3.8-27B (1.35$\times$), while trailing on Qwen3.6-35B-A3B (0.83$\times$).
\tierxv also retains a higher share of default throughput at $c=8$ than at $c=64$ on A100 (52--55\%) and MI325X (49--54\%), and on B200 it stays ahead of SGLang's deterministic mode at $c=8$ on both Qwen3-8B (1.28$\times$) and Qwen3.5-4B (1.11$\times$).

\begin{figure}[t]
\centering
\includegraphics[width=\linewidth]{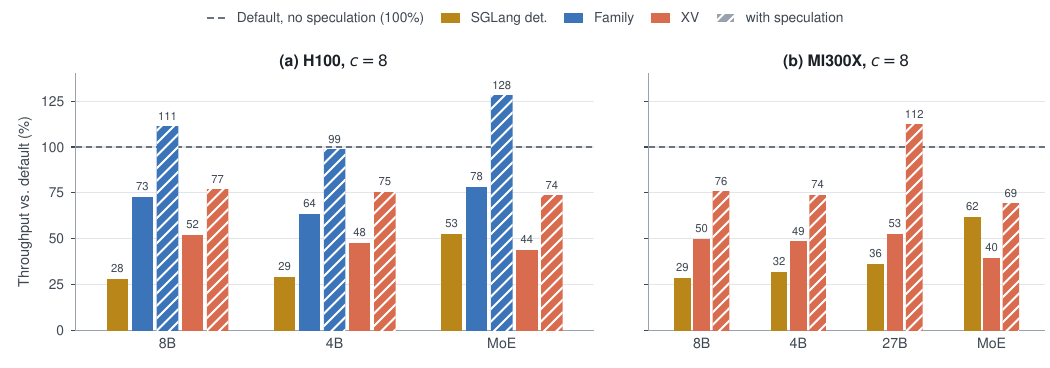}
\caption{\textbf{Throughput recovery with bit-identical speculative decoding at $c=8$, normalized to default SGLang without speculation on the same GPU.}
(a)~NVIDIA H100 across Qwen3-8B (EAGLE-3), Qwen3.5-4B (MTP), and Qwen3.6-35B-A3B (MTP).
(b)~AMD MI300X across all four models (EAGLE-3 on 8B and MTP on the three GDN models).}
\label{fig:spec}
\end{figure}

\paragraph{Recovering throughput with speculative decoding.}
Speculative decoding preserves output bits under \sys, allowing deployments to enable MTP or EAGLE-3 to recover throughput (Figure~\ref{fig:spec}).
On H100 at $c=8$ (Figure~\ref{fig:spec}a), speculation lifts \tierfam to 99--128\% of non-speculative default throughput, or 2.4--4.0$\times$ SGLang's deterministic mode without speculation.
On H100 Qwen3.8-27B at $c=8$, \tierfam with MTP reaches 699\,tok/s (170\% of default), whereas \tierxv with MTP exceeds H100's 94\,GB memory.
Cross-vendor \tierxv with speculation reaches 74--77\% on H100 and 69--112\% on AMD MI300X (Figure~\ref{fig:spec}b), running 2.3--3.1$\times$ faster than SGLang's deterministic mode on Qwen3-8B, Qwen3.5-4B, and Qwen3.8-27B and reversing Qwen3.6-35B-A3B from 0.64--0.83$\times$ without speculation to 1.12--1.39$\times$ with MTP.
Against default SGLang with the same speculation enabled, \tierxv retains 46\% across all four models on MI300X.
Comparable $c=8$ recovery holds on MI325X (79--117\% of non-speculative default), H200 (68--76\%), and B200 (1.77--1.93$\times$ SGLang's deterministic mode on 4B and 8B).
At high concurrency ($c=64$) on H100, speculation still lifts \tierfam to 88\% on 8B and 76\% on 4B, but does not help \tierxv on Qwen3-8B ($-12\%$) or Qwen3.5-4B ($+1\%$) as exact integer matrix products already saturate compute; on sparse MoE at $c=64$, MTP still lifts \tierxv to 56--66\% across MI325X, H200, and B200.

\subsection{Case Studies}
\label{sec:eval-cases}

Bringing \sys to new GPUs broke bit-exactness four times.
Each failure was first seen by the end-to-end check, was then located by the operator and module checks (\S\ref{sec:overview}), and was fixed in the execution without changing any reference archive.
We describe two of them in detail.

\begin{table}[t]
\caption{\textbf{Minimal reproducer of the TF32 lowering on B200.} The kernel is one $64\times 64\times 64$ FP32 dot product compiled by Triton~3.7 for H100 and for B200.}
\label{tab:b200-repro}
\vspace{4pt}
\centering
\scriptsize
\setlength{\tabcolsep}{4pt}
\resizebox{\linewidth}{!}{%
\begin{tabular}{@{}l c c c@{}}
\toprule
\textbf{Kernel pattern} & \textbf{H100 instruction} & \textbf{B200 instruction} & \textbf{Same bits} \\
\midrule
FP32 operands loaded from memory & \texttt{fma.rn.f32} & \texttt{fma.rn.f32} & \cmark \\
BF16 operands loaded from memory, converted to FP32 & \texttt{fma.rn.f32} & \texttt{tcgen05.mma kind::tf32} & \xmark \\
As above, with a runtime $\times 1.0$, an inline-assembly barrier, or an \texttt{int16} bitcast & \texttt{fma.rn.f32} & \texttt{tcgen05.mma kind::tf32} & \xmark \\
As above, with other warp counts, pipeline stages, or block pointers & \texttt{fma.rn.f32} & \texttt{tcgen05.mma kind::tf32} & \xmark \\
16 or 32 rows & \texttt{fma.rn.f32} & \texttt{fma.rn.f32} & \cmark \\
64 rows issued as two 32-row dot products & \texttt{fma.rn.f32} & \texttt{fma.rn.f32} & \cmark \\
\bottomrule
\end{tabular}}
\end{table}

\paragraph{TF32 lowering on B200 (\layer{4}).}
On its first B200 run, \tierxv agreed with itself across runs but matched the MI325X archive on 0/64 Qwen3-8B responses, with a difference at the first token.
The operator check passed 162 of 172 operators, and the module trace pointed to the attention of layer~0.
The compiled code showed that four kernels computed FP32 dot products with a TF32 matrix instruction on B200, where H100 runs 2,048 ordered FMA instructions.
Table~\ref{tab:b200-repro} isolates the trigger.
Barriers on the operands do not prevent the lowering, and only dot products of at most 32 rows avoid it.
Splitting the dot products into 32-row blocks fixed Qwen3-8B but left Qwen3.5-4B at 0/8, as the split changed which multiply and add pairs the compiler fused in the GDN kernel and moved 3 of 778K intermediate values by one ulp.
After we matched the fusion pattern of H100 (\S\ref{sec:hw-compiler}), 171 of 172 operators passed, the remaining one being a vendor normalization that \tierxv does not call, and B200 matched MI325X on 736/736 responses.

\paragraph{Per-architecture normalization kernel (\layer{3}\,\layer{4}).}
With that fix in place, \tierfam and \tiercross still failed on B200 for the three GDN models (0/64 on Qwen3.5-4B with and without MTP, and 0/32 on Qwen3.8-27B and Qwen3.6-35B-A3B), while Qwen3-8B passed 64/64 and \tierxv passed on all four models.
This pattern points to an operator that only the three models use and that \tierxv replaces.
The module trace identified the fused residual RMSNorm, which FlashInfer compiles separately for each architecture.
On H100, each thread sums 80 squares in one FMA chain.
On B200, the compiler emits packed two-lane multiply and add instructions, which round each square before adding it and sum even and odd elements separately.
In a standalone probe, 4 of 2,048 output rows differed.
\sys now runs a Triton kernel with the H100 reduction order on non-Hopper GPUs (\S\ref{sec:hw-compiler}), which restored 192/192 responses in each tier at a cost of 0.6--4.2\% of \tierfam throughput on B200 at $c=64$.

\paragraph{Runtime choices (\layer{2}).}
The other two failures came from runtime defaults.
At $\text{TP}=4$ on H200, \tierxv matched 0/224 responses of the single-GPU MI325X archive, while $\text{TP}=2$ passed.
Adding two partial sums gives the same result in either order, so two GPUs hid the order of the all-reduce.
The ordered all-reduce (\S\ref{sec:runtime-tp}) restored 224/224.
On B200, Qwen3.6-35B-A3B failed at startup as SGLang selects a different MoE backend on Blackwell, and pinning the backend (\S\ref{sec:runtime-kernels}) restored 32/32 with and without MTP.

%% file: tables/table4.tex
\begin{table}[t]
\centering
\caption{\textbf{Bit-identical responses across GPUs, tiers, and runtime features.}
Each entry gives the responses that are bit-identical to the reference archive, out of those compared.
(a)~Cross-GPU comparisons, including repeated runs and runs with different per-GPU kernels (\S\ref{sec:hw-execution}).
(b)~One \tierxv run per model and runtime feature on H100, H200, and B200, with 512 new tokens unless noted.
Models are abbreviated by size, and MoE is Qwen3.6-35B-A3B.}
\label{tab:cross-matrix}
\vspace{4pt}
\scriptsize

\textbf{(a) Comparisons by tier and GPU}\\[3pt]
\setlength{\tabcolsep}{3.5pt}
\renewcommand{\arraystretch}{1.15}
\begin{tabularx}{\linewidth}{>{\raggedright\arraybackslash}X c c cc cc c c}
\toprule
& \textbf{Ampere} & \textbf{Ada} & \multicolumn{2}{c}{\textbf{Hopper}} & \multicolumn{2}{c}{\textbf{Blackwell}} & \textbf{CDNA3} & \\
\cmidrule(lr){2-2}\cmidrule(lr){3-3}\cmidrule(lr){4-5}\cmidrule(lr){6-7}\cmidrule(lr){8-8}
\textbf{Tier (reference)} & \textbf{A100} & \textbf{L40S} & \textbf{H100} & \textbf{H200} & \textbf{B200} & \textbf{PRO~6000} & \textbf{MI300X} & \textbf{Total} \\
\midrule
\tierfam (H100)   & \namark & \namark & reference   & 128/128     & 256/256     & 32/32   & \namark & 416/416 \\
\tiercross (H100) & 264/264 & 64/64   & reference   & 64/64       & 640/640     & 96/96   & \namark & 1,128/1,128 \\
\tierxv (MI325X)  & 168/168 & 64/64   & 1,792/1,792 & 6,142/6,142 & 3,531/3,531 & 192/192 & 448/448 & 12,337/12,337 \\
\midrule
\rowcolor{tBlue!22}
\textbf{All tiers}     & \textbf{432/432} & \textbf{128/128} & \textbf{1,792/1,792} & \textbf{6,334/6,334} & \textbf{4,427/4,427} & \textbf{320/320} & \textbf{448/448} & \textbf{13,881/13,881} \\
\bottomrule
\end{tabularx}

\vspace{7pt}
\textbf{(b) \tierxv runs by runtime feature, compared with the MI325X archive}\\[3pt]
\setlength{\tabcolsep}{12pt}
\renewcommand{\arraystretch}{1.14}
\begin{tabularx}{\linewidth}{>{\raggedright\arraybackslash}X c c c}
\toprule
\textbf{Runtime feature} & \textbf{H100} & \textbf{H200} & \textbf{B200} \\
\midrule
Standard run (4B, 8B, 27B, MoE)                  & 192/192 & 192/192     & 192/192 \\
Speculative decoding (MTP, EAGLE-3, DFlash)      & 224/224 & 192/192     & 192/192 \\
Top-$k$/top-$p$ sampling (4B, 8B)                & 128/128 & 128/128     & 128/128 \\
Prefix caching (4B, 8B)                          & 256/256 & 256/256     & 256/256 \\
1,024-token generation (8B)                      & 32/32   & 32/32       & 32/32 \\
Evaluation pool, up to 4,096 tokens              & 384/384 & 1,819/1,819 & 1,819/1,819 \\
Tensor parallelism, TP\,=\,2 and 4 (four models) & \namark & 512/512     & \namark \\
\bottomrule
\end{tabularx}
\end{table}

%% file: tables/table6.tex
\begin{table}[t]
\caption{\textbf{Accuracy and numerical fidelity under \sys.}
(a)~Task accuracy on the evaluation pool with one sample per problem. Default SGLang was run on H200 and MI325X; \tierxv produces identical responses and scores across GPUs (Table~\ref{tab:cross-matrix}).
(b)~Mean per-token log-probability error against HuggingFace FP32 on 64 fixed sequences (65,536 tokens per model) on H100, with rows below the first giving relative changes versus default SGLang and 95\% confidence intervals.}
\label{tab:accuracy}
\vspace{4pt}
\centering
\scriptsize
\setlength{\tabcolsep}{3pt}
\begin{minipage}[t]{0.37\linewidth}
\centering
\textbf{(a) Task accuracy (\%)}\\[3pt]
\begin{tabular}[t]{@{}lccc@{}}
\toprule
& \multicolumn{2}{c}{\textbf{Default SGLang}} & \\
\cmidrule(lr){2-3}
\textbf{Model, benchmark} & \textbf{H200} & \textbf{MI325X} & \textbf{\tierxv} \\
\midrule
8B, MATH-500 & 55.0 & 48.6 & 54.0 \\
8B, GSM8K    & 87.0 & 85.1 & 87.9 \\
4B, MATH-500 & 84.8 & 87.8 & 87.2 \\
4B, GSM8K    & 93.7 & 94.0 & 93.5 \\
\bottomrule
\end{tabular}
\end{minipage}\hfill
\begin{minipage}[t]{0.62\linewidth}
\centering
\textbf{(b) Error against FP32}\\[3pt]
\begin{tabular}[t]{@{}lcc@{}}
\toprule
\textbf{Configuration} & \textbf{Qwen3-8B} & \textbf{Qwen3.5-4B} \\
\midrule
Default SGLang, mean $|\Delta \log p|$ & $7.99\times 10^{-3}$ & $5.50\times 10^{-3}$ \\
\midrule
SGLang deterministic mode & $-$0.6\% [$-$2.3, $+$1.1] & $+$0.4\% [$-$1.2, $+$2.3] \\
\tierfam                  & $-$0.1\% [$-$1.8, $+$1.5] & $-$0.1\% [$-$1.7, $+$1.6] \\
\tiercross                & $+$0.2\% [$-$1.8, $+$2.3] & $+$1.2\% [$-$0.6, $+$3.0] \\
\tierxv                   & $-$0.3\% [$-$2.0, $+$1.5] & $+$2.8\% [$+$1.1, $+$4.6] \\
\bottomrule
\end{tabular}
\end{minipage}
\end{table}

%% file: sections/7_discussion.tex
\section{Discussion and Limitations}
\label{sec:discussion}

\paragraph{Compiler trust and portability beyond dense \texttt{int8}.}
Our Blackwell case studies (\S\ref{sec:eval-cases}) highlight a central lesson for deterministic serving.
Even when an algorithm is specified at the kernel level, JIT compilers silently alter instruction selection and multiply-add fusion across GPU targets.
Treating compiler and driver updates as execution changes that must pass the check gates (\S\ref{sec:overview}) turns silent cross-hardware regressions into failures caught before deployment.
Looking ahead, \tiercross and \tierxv currently build exact linear layers on dense \texttt{int8} matrix units (\bal), which every GPU we tested provides, from NVIDIA Ampere through Blackwell to AMD CDNA3.
As \sys separates the numerics plan from its execution, future accelerators that favor low-bit floating-point formats or higher FP32 throughput over dense \texttt{int8} could compute the same exact block sums with a different decomposition, without modifying the runtime-agnostic serving layer.

\paragraph{Remaining performance headroom.}
Two engineering directions can further narrow the throughput gap to default BF16 serving.
First, although our Blackwell \texttt{int8} kernel cuts linear-layer prefill latency by up to 72\% relative to Triton \bal, it remains $6.1\times$ slower than BF16 cuBLAS at $M=4{,}096$, and further kernel work can narrow this gap without altering output bits.
Second, ordered-FP32 prefill attention leaves 8,192-token prompts at 14--18\% of default input throughput.
Porting our CUDA prefill kernels to ROCm HIP would accelerate long prompts on AMD with the same bits, whereas moving prefill attention to exact integer products would change the numerics plan and require a new reference archive.

\paragraph{Scope and verification boundaries.}
\sys currently covers unmodified BF16 inference forward passes across single-GPU serving and tensor-parallel degrees dividing four.
Quantized FP8/FP4 checkpoints, pipeline and expert parallelism, and end-to-end RL backward passes remain future work, as bit-identical on-policy RL additionally requires running the learner's forward pass under the same numerics tier and fixing backward reduction orders.
In our evaluation, all four checkpoints belong to the Qwen family (spanning dense, GDN hybrid, and sparse MoE architectures), our cross-GPU \tierfam and \tiercross runs cover 512-token generations, and 4,096-token cross-vendor parity is verified on the 1,819-problem evaluation pool for Qwen3.5-4B.
The extend path is verified through cold-and-warm prefix-cache runs, while chunked prefill of long prompts was not exercised end to end.
We expect additional model families and multi-node deployments to fit the five-layer design, whereas tensor-parallel degrees beyond four need a finer reduction grid and therefore a new numerics plan.

%% file: sections/8_related.tex
\section{Related Work}
\label{sec:related}

\paragraph{Single-architecture deterministic serving.}
Following studies showing that LLM outputs vary across runs and with batch size, GPU count, and GPU type~\citep{atil2024nondeterminism,yuan2025understanding}, \citet{he2025defeating} traced run-to-run variation to batch-dependent reduction trees and introduced batch-invariant operators~\citep{tml2025batchinvariantops} now integrated into SGLang and vLLM~\citep{sglang2025deterministic,vllm2026batchinvariance}.
Recent systems advance single-architecture determinism along three axes, extending invariance across distributed parallelism degrees~\citep{zhang2026tbik,zhu2026unimatch}, lowering serving overhead via verify-and-rollback execution~\citep{gond2026llm42,chu2026margingate}, fixed batch geometry~\citep{zhao2026corun,qi2026blocklock}, or pinned kernel dispatch~\citep{xin2026detent}, and establishing formal guarantees.
In particular, Vosti~\citep{qin2026vosti} formally verifies single-GPU forward-pass determinism in Rust and Verus for any deterministic external sampler.
Overall, none of these systems reports bit-exactness beyond one GPU microarchitecture or one shared tensor-core class~\citep{herbert2026fleet}, whereas \sys unifies runtime invariance (including drafter-invariant speculative decoding~\citep{daliri2024coupling}) with bit-exactness across GPU generations and vendors.

\paragraph{Cross-hardware reproducibility.}
Bit-exactness across hardware is fundamentally harder as native matrix and special-function units differ in accumulator width and rounding across designs~\citep{fasi2021tensorcores,khattak2026amdmatrix,xie2026sfusim}, producing cross-vendor divergence that upcasting alone only mitigates rather than eliminates~\citep{fuadi2026crova}.
Prior work stops short of full-engine unmodified BF16 serving in three ways.
One line narrows scope to standalone kernels and layers, or training passes, aligning linear layers across NVIDIA generations~\citep{cooper2026crossarch}, matching cuBLAS or checking PTX/GCN equivalence statically~\citep{yang2026tamingbitwise}, or targeting cross-vendor MXFP4 training~\citep{rhyner2026certisum}.
A second line alters the checkpoint representation through integer or ternary quantization~\citep{barry2026detllm,karim2026tritify,chen2026integeralibi,chen2026pow2int8}.
A third line in verifiable inference does not require cross-GPU parity, and instead tolerates floating-point drift~\citep{ong2025toploc,karvonen2025difr}, pins one GPU architecture~\citep{alves2026eigenai}, or emulates NVIDIA arithmetic on CPUs~\citep{badash2026hawkeye,cankaya2026bitexact}.
In contrast, \sys delivers end-to-end bit-exactness on unmodified BF16 checkpoints inside a full serving engine across both NVIDIA GPU generations and AMD GPUs.

\paragraph{Exact arithmetic building blocks.}
\bal adapts the Ozaki scheme~\citep{ozaki2012errorfree}, which decomposes floating-point matrix products into exact slices and has been widely used to emulate accurate FP64 matrix multiplication on tensor cores~\citep{mukunoki2020dgemm,ootomo2024dgemm,uchino2025ozaki,ozaki2026schemeii}.
FP64 emulation optimizes for numerical accuracy, and concurrent work uses a row-scaled Ozaki integer reference to diagnose MoE routing flips, with zero divergence across three NVIDIA GPUs~\citep{zhang2026beyond}.
\sys repurposes balanced signed-digit splitting for BF16 serving in a full engine, where the goal is bit agreement across GPU generations and vendors with a single FP32 rounding per block.
Similarly, \tierxv's 64-bit fixed-point reductions draw on reproducible summation~\citep{demmel2015reproducible,ahrens2020reproducible}, a principle that UniMatch also uses to remove floating-point reduction-order dependence~\citep{zhu2026unimatch}, and extend order-independent reductions end to end across GPU vendors.

%% file: sections/9_conclusion.tex
\section{Conclusion}
\label{sec:conclusion}

Deterministic LLM serving cannot rest on implicit trust in any layer of the serving stack, from sampling and the serving runtime down through kernels, compiler lowering, and GPU arithmetic.
\sys turns bit-exactness into an explicit, verifiable systems invariant by decoupling what arithmetic is computed from how it executes, pairing one logical-coordinate numerics plan with three progressive hardware trust tiers (\tierfam, \tiercross, and \tierxv) and multi-level check gates.
Across NVIDIA and AMD GPUs and four unmodified BF16 models, \sys produces bit-identical tokens and FP32 log-probabilities in all 13,881 cross-GPU comparisons under modern runtime features.
\sys retains 60--81\% of default throughput within a GPU family and up to 55\% across vendors without speculation, and reaches 99--128\% (\tierfam) and 69--112\% (\tierxv) of non-speculative default with bit-identical speculative decoding.
By replacing implicit, single-architecture assumptions with an explicit full-stack invariant, \sys makes reproducible evaluation, stable on-policy RL, and verifiable serving portable across heterogeneous GPU fleets.

Our source code will be released at \url{https://github.com/Afterglow231/SamePath}.